\documentclass[letterpaper,12pt]{extarticle}
\usepackage{graphicx}
\usepackage{bm}
\usepackage{preamble}
\usepackage{setspace}
\usepackage{xfrac,nicefrac}
\usepackage[font=small,labelfont=bf]{caption}
\usetikzlibrary{calc}
\usepackage{amsmath,amssymb}
\usetikzlibrary{decorations.pathmorphing}

\definecolor{refkey}{rgb}{0.9451,0.2706,0.4941}
\definecolor{labelkey}{rgb}{0.9451,0.2706,0.4941}
\usepackage{cite}

\def\z2{$\mathbb{Z}_2$}

\definecolor{darkgray}{rgb}{0.33, 0.33, 0.33}
\usepackage{braket}
\newcommand{\kket}[1]{\left|\left.#1\right\rangle\!\right\rangle}

\newcommand{\Tr}{{\mathop{\mathrm{Tr}}}}

\usepackage[left=30mm,right=30mm,top=30mm,bottom=30mm]{geometry}
\usetikzlibrary{arrows.meta,calc}
\usepackage{authblk}
\numberwithin{equation}{section}
\definecolor{MyGreen}{RGB}{10,120,10}
\usetikzlibrary{shapes.misc}
\tikzset{cross/.style={cross out, draw=black, minimum size=2*(#1-\pgflinewidth), inner sep=0pt, outer sep=0pt},
cross/.default={1pt}}
\usetikzlibrary{positioning}
\usepackage{mdframed}
\allowdisplaybreaks[1]

\usetikzlibrary{shapes.arrows}

\begin{document}
\onehalfspacing
\title{
% \Huge
% Eight Majoranas on a Villain lattice
% The Eight Majoranas of Villain
Lattice chiral triality and the Maldacena--Ludwig boundary condition in the fermionic Villain model
}

\author[$\mathbf{8}_v$]{Tokiro Numasawa}
\affil[$\mathbf{8}_v$]{\it \small
Institute for Solid State Physics,
The University of Tokyo, Chiba 277-8581, Japan}

\author[$\mathbf{8}_s$]{Keita Tsuji}
\affil[$\mathbf{8}_s$]{\it \small
Kavli Institute for the Physics and Mathematics
of the Universe {\sc (wpi)},\par
The University of Tokyo, Chiba 277-8583, Japan}

\author[$\mathbf{8}_c$]{Masataka Watanabe}
\affil[$\mathbf{8}_c$]{\it \small
Faculty of Science,
The University of Tokyo, Tokyo 113-0033, Japan}

\date{}
\pagenumbering{gobble}

\begingroup
\renewcommand{\thefootnote}{$\mathbf{8}_v$}
\footnotetext{\href{mailto:numasawa@issp.u-tokyo.ac.jp}
{numasawa@issp.u-tokyo.ac.jp}}

\renewcommand{\thefootnote}{$\mathbf{8}_s$}
\footnotetext{\href{mailto:keita.tsuji@ipmu.jp}
{keita.tsuji@ipmu.jp}}

\renewcommand{\thefootnote}{$\mathbf{8}_c$}
\footnotetext{\href{mailto:max.washton@gmail.com}
{max.washton@gmail.com}}
\endgroup

\maketitle

\thispagestyle{empty}
\begin{abstract}
Motivated by the fermion--monopole scattering problem, we study how
a fermion wavepacket reflects from the Maldacena--Ludwig boundary
in an exactly solvable lattice model. Using four copies of the
fermionic modified Villain model, we gauge the chiral fermion parity
and construct a non-invertible lattice operator that implements
chiral triality. We derive its action on a pair of left-moving fermions: their product maps to two spinor twist operators
joined by a chiral fermion parity string. Applying triality to the
$SO(8)$ Gross--Neveu interaction gives a fermionic modified Villain realization of the Fidkowski--Kitaev interaction. Taking its strong-coupling limit
on a half-line yields the Maldacena--Ludwig boundary and its residual
Gauss law constraint. We verify the boundary condition from the
finite-size spectrum and follow the scattering in real time. When
a left-moving wavepacket carrying unit charge in one flavor reflects
from the boundary, the outgoing right-moving wavepacket carries
a mean charge of $1/2$ in each of the four flavors. We construct
a microscopic operator with these spinor charges at the endpoint of
a $(-1)^{F_R}$ string extending to the boundary and confirm that the fermion is scattered into the twisted sector spinor particle.
\end{abstract}
\newpage
\pagenumbering{arabic}
\pagestyle{plain}
% \onehalfspacing
\tableofcontents
%\newpage

% \newcommand\mc[1]{\mathcal{#1}}
% \newcommand\N{{\mathcal{N}}}
% \renewcommand\L{{\mathcal{L}}}
% \newcommand\todo[1]{\textcolor{red}{(#1)}}
% \newcommand\beq{\begin{equation}}
% \newcommand\eeq{\end{equation}}

%%list MonopoleScattering

\setcounter{tocdepth}{2}

\newpage

\section{Introduction}
\label{sec:intro}

What happens to wavepackets of fermions when scattered by the Maldacena--Ludwig wall {\it microscopically}?
This is our central question in this paper.

The monopole scattering problem is a long-standing problem in high energy physics.
Callan and Rubakov found that the magnetic monopole catalyzes baryon decay \cite{Callan:1982ac,Rubakov:1982fp,Callan:1982au,Callan:1983tm}.
A striking feature of their analysis emerges when a single massless fermion scatters off a monopole. In the four-flavor theory, Callan found that the outgoing $J=0$ wave carries half-integer fermion number in each flavor, raising the question of what state in the four-dimensional theory carries these quantum numbers.

In the effective $ 1+1 $-dimensional description of the $s$ wave,
these half-integer charges have a natural interpretation.
Maldacena and Ludwig showed that, in the four-flavor theory, an
incoming fermion scatters into a collective excitation transforming
in a spinor representation of $ \mathrm{Spin}(8) $~\cite{Maldacena:1995pq}.
In the language of topological defects, the outgoing excitation
belongs to a twisted sector: it is created by a twist operator
attached to a symmetry line that ends on the monopole
boundary~\cite{vanBeest:2023dbu}.
For four flavors, this line acts as $ (-1)^{F_R} $ on the radial
fermions. The boundary itself also admits a defect interpretation.
Unfolding the half-line turns
the boundary into a non-invertible duality defect associated with
gauging this $ \mathbb{Z}_2 $ symmetry~\cite{Ohmori:unpublished,Wei:2026fsn}.
In principle, we can embed the monopole scattering in the $SU(2)$ gauge field coupled to four Weyl fermions in the fundamental representation and adjoint Higgs fields in a Higgs phase in which $SU(2)$ is broken to $U(1)$ \cite{Sen:1983yq,Kitano:2021pwt}.
Then we can study the scattering of the fermions off an 't Hooft--Polyakov monopole.
We can ask what the constituent is of the exotic particles after the monopole scattering in microscopic variables.
However, the model is not solvable and it is difficult to follow the dynamics exactly.

Here, we instead study the solvable microscopic 1+1d model that realizes the Maldacena--Ludwig wall \cite{Maldacena:1995pq}, which is  the simplest example of the dyon boundary condition.
This leads to two closely related questions. 
The first is to construct a chiral triality operator and determine its action on pairs of fermion operators. 
The second is to realize the Maldacena--Ludwig boundary condition in a local lattice Hamiltonian and follow the real-time evolution of incident wavepackets.

To this end, we study four copies of the fermionic Villain lattice model\cite{Sulejmanpasic:2019ytl,Gorantla:2021svj,Fazza:2022fss,Cheng:2022sgb,Seifnashri:2026ema,Lu:2026itw,Gross:1990ub}. 
Its Hamiltonian is quadratic in bosonic variables, while auxiliary Majorana fermions and Gauss-law constraints encode its fermionic structure\cite{Seifnashri:2026ema,Lu:2026itw}. 
This combination provides exact control over the dynamics while retaining the chiral symmetries at finite lattice spacing. 
We construct a non-invertible chiral triality operator and derive exact lattice identities relating fermion bilinears to pairs of spinor operators connected by a chiral fermion-parity string. 
We also derive the Maldacena--Ludwig boundary by introducing Fidkowski--Kitaev interactions on a half-line and taking their strong-coupling limit. 
The resulting boundary Hamiltonian remains quadratic in bosonic variables, allowing us to compute the evolution of charge and energy densities during scattering.

This construction also provides a microscopic perspective on the triality of eight Majorana fermions. Triality plays a role in several areas of physics.
In high energy physics, triality plays an essential role to show the relation between the Green--Schwarz \cite{Green:1980zg,Green:1981yb,Green:1981ya,Green:1981xx} and Ramond--Neveu--Schwarz \cite{Ramond:1971gb,Neveu:1971rx} formulations of superstring theory in light-cone gauge.
In condensed matter physics, triality exists behind the interaction-induced reduction of free-fermion classifications of symmetry-protected topological phases\cite{Fidkowski:2009dba,Ryu_2012,Qi:2012gjs}.
A common ingredient is the special role of eight Majorana fermions, for which the $\mathbb Z_8$ anomaly of chiral fermion parity vanishes. This cancellation permits the gauging involved in chiral triality and removes the corresponding anomaly obstruction to symmetry-preserving gapping. Our lattice construction makes these operations explicit in terms of microscopic degrees of freedom.

The rest of the paper is organized as follows.
In Section~\ref{sec:review}, we review the fermionic modified Villain model and introduce our conventions.
In Section~\ref{sec:gauging}, we explicitly gauge the chiral fermion parity symmetry of four copies of the model.
We compute the spectrum of the gauged theory and show that it agrees with that of the original theory upon exchanging the vector and spinor representations in the left-moving sector.
In Section~\ref{sec:TrialityOp}, we construct the chiral triality operator as a non-invertible symmetry of the lattice model.
We show that it maps pairs of left-moving fermion operators to pairs of spinor twist operators connected by a chiral fermion-parity string.
In Section~\ref{sec:SMG}, we construct the Fidkowski--Kitaev interaction by applying chiral triality to the Gross--Neveu interaction.
We show that the resulting model has a unique gapped ground state in the strong-coupling limit and realizes symmetric mass generation.
We then construct the Maldacena--Ludwig boundary condition as an interface between this gapped phase and the massless phase.
In Section~\ref{sec:MLbdy}, we derive the finite-size spectrum of the model with Maldacena--Ludwig boundary conditions and show that the corresponding partition functions reproduce the continuum results in the scaling limit.
In Section~\ref{sec:WavePacket}, we study the real-time scattering of a fermion wavepacket from the Maldacena--Ludwig boundary.
We determine the charges of the reflected wavepacket and identify the outgoing excitation as a spinor in the twisted sector by computing its overlap with states created by microscopic lattice operators.
Finally, we conclude in Section~\ref{sec:conclusion}.

\section{Modified Villain Hamiltonian formalism}
\label{sec:review}
In this section, we review the fermionic modified Villain model and introduce the notation used throughout this paper.
We first describe the lattice Hamiltonian, the gauge constraints, and the symmetries of the model.
We then introduce the staggered boson description, in which fermionic T-duality takes a particularly simple form as a lattice translation.
This observation will play an important role in our construction of the chiral triality operator in Section~\ref{sec:TrialityOp}.
Finally, we introduce the four-flavor model, which will be the main subject of the rest of this paper.

\subsection{Bosonic modified Villain Hamiltonian}

Let us start from the modified Villain theory of compact bosons, which then will be fermionized into Dirac fermions later on.
The field content of the bosonic modified Villain theory is the following.
First we assign a non-compact scalar on each site, denoted as $\phi_j\in \mathbb{R}$.
The canonical momentum $p_j$ satisfies $[\phi_j,p_k]=i\delta_{jk}$.
We use $N$ for the number of lattice sites on a finite chain. On the infinite chain, $j$ runs from $-\infty$ to $\infty$.

As we would like to realize compact scalars in the end, we will compactify the scalar $\phi_j\sim \phi_j+2\pi $ by gauging $2\pi \mathbb{Z}$ inside $\mathbb{R}$.
On each link $(j,j+1)$ we introduce the integer-valued gauge field $\tilde p_{j+\frac12}$.
The gauge transformation is defined as
\begin{align}
    \phi_j \mapsto \phi_j + 2\pi n_j, \qquad \tilde{p}_{j+\frac{1}{2}} \mapsto \tilde{p}_{j+\frac{1}{2}}+(n_{j+1}-n_{j}),
\end{align}
where $n_j\in \mathbb{Z}$.
In the unconstrained Hilbert space we promote $\tilde p_{j+\frac12}$ to an operator with real spectrum.
We recover integer eigenvalues on the physical Hilbert space by imposing $\exp(2\pi i\tilde p_{j+\frac12})\approx1$.
Its conjugate coordinate is $\tilde\phi_{j+\frac12}$, with $[\tilde\phi_{j+\frac12},\tilde p_{k+\frac12}]=i\delta_{jk}$.
As the gauge transformation of shifting the state at site $j$ by $n_j = 1$ should be a unit operator on the physical Hilbert space, we impose the Gauss law constraint as
$\exp\left[-i\left(2\pi p_j + \tilde{\phi}_{j+\frac{1}{2}}-\tilde{\phi}_{j-\frac{1}{2}}\right)\right]\approx 1$.

We are ready to present the modified Villain Hamiltonian for a compact scalar of radius $R$. It is a quadratic Hamiltonian of the form
\begin{equation}
    H=\sum_{j=1}^N\left[\frac{1}{2R^2}p_j^2+\frac{R^2}{2}\left(\frac{\phi_{j+1}-\phi_j}{2\pi}-\tilde{p}_{j+\frac{1}{2}}\right)^2\right],
\end{equation}
with restrictions to the physical (bosonic) Hilbert space we recap as
\begin{align}
    % \text{\tt Bosonic}: \qquad 
    \exp\left[{i 2\pi \tilde{p}_{j+\frac{1}{2}}}\right]\approx 1, \qquad \exp\left[i\left(2\pi p_j + \tilde{\phi}_{j+\frac{1}{2}}-\tilde{\phi}_{j-\frac{1}{2}}\right)\right]\approx 1.
    \label{eq:gauss-law-bosonic}
\end{align}

This theory has a global $U(1)_m\times U(1)_w$ symmetry, whose generators $Q_{m,w}$ are
\begin{align}
    Q_m \equiv \sum_{j=1}^Np_j, \qquad Q_w \equiv \sum_{j=1}^N \left(\tilde{p}_{j+\frac{1}{2}}-\frac{\phi_{j+1}-\phi_j}{2\pi}\right).
\end{align}
We can explicitly check that they commute with the Hamiltonian.
We define the gauge-invariant charge densities $m_j$ and $w_{j+\frac{1}{2}}$ for $U(1)_m$ and $U(1)_w$, respectively, as
\begin{align}
    m_j \equiv p_j, \qquad w_{j+\frac{1}{2}} \equiv \tilde{p}_{j+\frac{1}{2}}-\frac{\phi_{j+1}-\phi_j}{2\pi}.
\end{align}
Incidentally, by using this notation, we can write the Hamiltonian as
\begin{equation}
    H=\sum_{j=1}^N\left[\frac{1}{2R^2}p_j^2+\frac{R^2}{2}w_{j+\frac{1}{2}}^2\right].
\end{equation}

By using its quadratic form, one can then see what are the gapless modes that appear from the Villain Hamiltonian.
As expected, we obtain one left-moving and one right-moving boson, charged under chiral $U(1)_L$ and $U(1)_R$ symmetries \cite{Cheng:2022sgb}.
Their generators $Q_{L,R}$ can be written as linear combinations of $Q_{m,w}$ as
\begin{align}
    Q_L\equiv \frac{1}{\sqrt{2}}\left(\frac{Q_m}{R}-RQ_w\right), \qquad Q_R\equiv \frac{1}{\sqrt{2}}\left(\frac{Q_m}{R}+RQ_w\right),
\end{align}
whereas we define their charge densities as
\begin{align}
    \rho_{L,j}\equiv \frac{1}{\sqrt{2}}\left(\frac{m_j}{R}-Rw_{j+\frac{1}{2}}\right), \qquad \rho_{R,j}\equiv \frac{1}{\sqrt{2}}\left(\frac{m_j}{R}+Rw_{j+\frac{1}{2}}\right).
    \label{eq:leftrightcurrent}
\end{align}
By using these charge densities the Hamiltonian can also be written as
\begin{equation}
    H=\sum_{j=1}^N\frac{1}{2}\left(\rho_{L,j}^2+\rho_{R,j}^2\right).
\end{equation}

Finally, it is important to understand the consequence from the constraints of physical Hilbert spaces to quantization of charges.
For example, the allowed gauge invariant vertex operators are of the form $\exp\left[i(n_m\phi_j+n_w \tilde{\phi}_{k+\frac{1}{2}})\right]$, where $n_m,\, n_w\in \mathbb{Z}$.
We can also multiply \eqref{eq:gauss-law-bosonic} through the whole periodic lattice to see that we have $Q_m,\,Q_w\in \mathbb{Z}$ on the physical Hilbert space.

\subsection{Fermionic modified Villain Hamiltonian}

At the specific radius for the compact boson, $R=1/\sqrt{2}$, one can fermionize the compact boson theory to get a theory of a free Dirac fermion.
This is done by modifying the constraints on the physical Hilbert space as we will see later.
Let us start from the modified Villain Hamiltonian at $R=\frac{1}{\sqrt{2}}$,
\begin{equation}
    \label{eq:villain-hamiltonian}
    H=\sum_{j=1}^N\left(m_j^2+\frac{1}{4}w_{j+\frac{1}{2}}^2\right).
\end{equation}
The charge lattice $(Q_L,Q_R)=(Q_m-\frac{1}{2}Q_w,Q_m+\frac{1}{2}Q_w)$ of allowed vertex operators from the bosonic Gauss constraint is, as we saw in the previous subsection, spanned by $(1,1)$ and $(1/2,-1/2)$.

In order to get a theory of a free Dirac fermion, we fermionically gauge the $\mathbb{Z}_2\subset U(1)_w$ group of the bosonic theory.
This results in changing the charge lattice $(Q_L,Q_R)$ to be generated by $(1,0)$ and $(0,1)$, and declaring operators with $Q_L+Q_R\in 2\mathbb{Z}+1$ to be fermions \cite{Hsieh:2020uwb}.
On the Villain lattice, this can be implemented in the following way.
We first tensor the bosonic Hilbert space on each site by $\operatorname{Span}\left\{\ket{\downarrow}_j,\ket{\uparrow}_j\right\}\simeq \mathbb{C}^2$. The auxiliary Majoranas $\psi_j$ and $\tilde{\psi}_j$ act on this two-state space and obey $\psi_j^2=\tilde{\psi}_j^2=1$ and $\{\psi_j,\tilde{\psi}_j\}=0$. We combine them into a complex fermion,
\begin{gather}
    c^\dagger_j \equiv \frac{\psi_j-i\tilde{\psi}_j}{2}, \qquad c_j \equiv \frac{\psi_j+i\tilde{\psi}_j}{2}, \qquad \left\{c^\dagger_j, c_j\right\}=1, \\
    c_j\ket{\downarrow}_j=0,\qquad \ket{\uparrow}_j=c_j^\dagger \ket{\downarrow}_j, \qquad c_j^\dagger \ket{\uparrow}_j=0.
\end{gather}
We define the fermion parity using $(-1)^{F_j}\equiv i\tilde{\psi}_j\psi_j=1-2c^\dagger_j c_j$.
Then we can find the correct Gauss law constraints from the fact that allow fermionic operators with charges $Q_L+Q_R\in 2\mathbb{Z}+1$:
\begin{align}
    \begin{split}
        G_{j+\sfrac{1}{2}}&\equiv i\psi_j\tilde{\psi}_{j+1}\exp\left[{i \pi \tilde{p}_{j+\frac{1}{2}}}\right]\approx 1, \\ 
        G_{j}&\equiv i\tilde{\psi}_{j}\psi_j\exp\left[i\left(2\pi p_j + \tilde{\phi}_{j+\frac{1}{2}}-\tilde{\phi}_{j-\frac{1}{2}}\right)\right]\approx 1.
    \end{split}
    \label{eq:gauss-law-fermionic}
\end{align}
In particular, left- and right-moving chiral fermions $\Psi_{L,R}$ at site $j$ (which have charges $(Q_L,Q_R)=(1,0)$ and $(0,1)$, respectively) will be represented as gauge invariant combinations\cite{Lu:2026itw}
\begin{align}
    \begin{gathered}
            \Psi_{L,j}\equiv \exp\left[i\left(\frac{\phi_j}{2}-\tilde{\phi}_{j+\frac{1}{2}}\right)\right]\psi_j, \qquad \Psi_{L,j+\frac{1}{2}}\equiv \exp\left[i\left(\frac{\phi_{j+1}}{2}-\tilde{\phi}_{j+\frac{1}{2}}\right)\right]\tilde{\psi}_{j+1}, \\
        \Psi_{R,j}\equiv \exp\left[i\left(\frac{\phi_j}{2}+\tilde{\phi}_{j+\frac{1}{2}}\right)\right]\psi_j,
        \qquad \Psi_{R,j+\frac{1}{2}} \equiv \exp\left[i\left(\frac{\phi_{j+1}}{2}+\tilde{\phi}_{j+\frac{1}{2}}\right)\right]\tilde{\psi}_{j+1}.
    \end{gathered}
    \label{eq:local-fermions}
\end{align}
We can indeed check that they commute with the fermionic Gauss law constraints, have fermion parity $-1$, and have correct charge assignments.

For any compactification radius $R>0$, we combine the momentum and winding
densities into a staggered boson $\Phi_\ell$~\cite{Berenstein:2023tru,Berenstein:2023ric,Berenstein:2024tdc,Berenstein:2025ocj} by defining
\begin{align}
    \Phi_{2j}=\frac{m_j}{R}, \qquad
    \Phi_{2j+1}=-R\,w_{j+\frac12}.
\end{align}
With this convention, $H=\tfrac12\sum_\ell\Phi_\ell^2$ and the fields satisfy
\begin{align}
    [\Phi_\ell,\Phi_{\ell'}]
    =\frac{i}{2\pi}\bigl(\delta_{\ell+1,\ell'}-\delta_{\ell-1,\ell'}\bigr).
\end{align}
At the free-fermion radius $R=1/\sqrt{2}$, we have
$\Phi_{2j}=\sqrt{2}\,m_j$ and $\Phi_{2j+1}=-w_{j+1/2}/\sqrt{2}$.
Fermionic T-duality~\cite{Lu:2026itw} then acts on the lattice variables as follows.
\begin{align}
&\phi_j \to 2\tilde{\phi}_{j+\frac12}, \quad \tilde{\phi}_{j+\frac12} \to \frac{\phi_{j+1}}{2}, \quad p_j \to\frac{1}{2}w_{j+\frac12}, \quad w_{j+\frac12} \to 2p_{j+1}, \notag \\
& \tilde{\psi}_j \to \psi_j, \quad \psi_j \to \tilde{\psi}_{j+1}.
\end{align}
On the staggered boson this gives $\Phi_\ell\mapsto-\Phi_{\ell+1}$.

We now construct an operator that implements this duality on the physical
Hilbert space. We will generalize the construction to chiral triality in
Section~\ref{sec:TrialityOp}.
Consider a periodic lattice with $N$ sites labeled by $j=0,\ldots,N-1$,
with Neveu--Schwarz boundary conditions for the fermions.
We can now write the fermionic T-duality operator as\footnote{Faddeev and Volkov discussed a similar product representation of the shift operator in~\cite{Faddeev:1993pe}.}
\begin{align}
    \mathcal{T}_L
    = W_0^L e^{-i\pi\Phi_1^2} e^{-i\pi\Phi_2^2}
    \cdots e^{-i\pi\Phi_{2N-1}^2},
    \label{eq:fermionic-T-duality}
\end{align}
where
\begin{align}
    W_0^L = \sum_{m\in\mathbb{Z}} (\Psi_{L,0})^{-2m} P_m^L,
    \qquad
    P_m^L = \frac{1}{2\pi}\int_0^{2\pi}d\theta\,
    e^{i\theta(Q_L-m)}.
\end{align}
In the Neveu--Schwarz sector, $Q_L$ takes integer values, so $P_m^L$
projects onto the sector with $Q_L=m$.
The unitary operator $\Psi_{L,0}$ carries left-moving charge $+1$.
Its power $(\Psi_{L,0})^{-2m}$ therefore maps charge $m$ to $-m$,
and $W_0^L$ implements charge conjugation on the left-moving zero mode.

By the staggered-boson commutation relations, the Gaussian product
alone sends $\Phi_\ell$ to $-\Phi_{\ell+1}$ for $1\leq\ell\leq 2N-2$.
At $\ell=0$ and $2N-1$, it adds an extra term
$\sum_{r=0}^{2N-1}\Phi_r=\sqrt{2}\,Q_L$.
Conjugation by $W_0^L$ cancels this term, giving
\begin{align}
    \mathcal{T}_L \Phi_\ell \mathcal{T}_L^{-1}
    = -\Phi_{\ell+1}
\end{align}
for all $\ell$ modulo $2N$. Thus $\mathcal{T}_L$ commutes with the
Hamiltonian and acts on the chiral charges as
\begin{align}
    \mathcal{T}_L Q_L \mathcal{T}_L^{-1} &= -Q_L,
    &
    \mathcal{T}_L Q_R \mathcal{T}_L^{-1} &= Q_R.
\end{align}
Using the Gauss law constraints~\eqref{eq:gauss-law-fermionic}, we find
that the gauge-invariant fermions in \eqref{eq:local-fermions} transform as
\begin{align}
    \mathcal{T}_L \Psi_{L,j} \mathcal{T}_L^{-1}
    &= \Psi_{L,j+\frac12}^{\dagger},
    &
    \mathcal{T}_L \Psi_{R,j} \mathcal{T}_L^{-1}
    &= \Psi_{R,j+\frac12}.
\end{align}
Thus fermionic T-duality acts microscopically as a half-site translation
combined with charge conjugation of the left-moving fermion.
In the staggered-fermion model, the same chiral charge conjugation translates
the second Majorana component by one site~\cite{Chatterjee:2024gje}.

\subsection{Four copies of the fermionic modified Villain model}

We consider four copies of the fermionic modified Villain model at the
free-fermion radius $ R=1/\sqrt{2} $. We label the copies by a flavor
index $ I=1,\ldots,4 $. The Hamiltonian of the decoupled theory is
$ H_0=\sum_{I=1}^4 H_0^{(I)} $, and we impose the Gauss law constraints
of the single-copy model separately for each flavor. Each copy gives
one massless Dirac fermion in the continuum limit, so the four-copy
theory contains eight Majorana fields of each chirality.

For each flavor $ I $, we denote the bosonic variables on site $ j $
by $ \phi_j^I $ and $ p_j^I $, and those on the link $ j+\tfrac12 $
by $\tilde{\phi}_{j+\frac12}^I$ and $\tilde{p}_{j+\frac12}^I$.
We denote the staggered boson of the same copy by $ \Phi_\ell^I $,
where $ \ell $ labels the sites of the staggered lattice.
We use boldface to collect the four flavor components into a vector.
For example,
\begin{align}
  \boldsymbol{\phi}_j
  &= (\phi_j^1,\phi_j^2,\phi_j^3,\phi_j^4)^T,
  &
  \boldsymbol{\Phi}_\ell
  &= (\Phi_\ell^1,\Phi_\ell^2,\Phi_\ell^3,\Phi_\ell^4)^T .
\end{align}
For a unit vector $ \boldsymbol{u} $ in flavor space, we denote the
component of $ \boldsymbol{X} $ along $ \boldsymbol{u} $ by
$ X^{\boldsymbol{u}} \equiv \boldsymbol{u}\cdot\boldsymbol{X} $.
Thus, for example, $ p_j^{\boldsymbol{u}}=\sum_{I=1}^4 u_I p_j^I $.
Explicitly, the Hamiltonian is 
\begin{align}
H_0 =  \sum_{I=1}^4\sum_{j=1}^N\left[\frac{1}{2R^2}(p_j^I)^2+\frac{R^2}{2}(w_{j+\frac{1}{2}}^I)^2\right] = \frac12\sum_{I=1}^4 \sum_{\ell=1}^{2N} (\Phi_{\ell}^I)^2 .
\end{align}

At each lattice site $ j $, we denote the two auxiliary Majorana
operators of flavor $ I $ by $ \psi_j^I $ and $ \tilde{\psi}_j^I $.
Their anticommutation relations are
\begin{align}
  \{\psi_j^I,\psi_k^J\}
  = \{\tilde{\psi}_j^I,\tilde{\psi}_k^J\}
  &= 2\delta_{jk}\delta^{IJ},
  &
  \{\psi_j^I,\tilde{\psi}_k^J\} &= 0 .
\end{align}
We use uppercase $ \Psi_{L,j}^I $ and $ \Psi_{R,j}^I $ for the
gauge-invariant lattice fermion operators defined in the preceding
subsection. The labels $ L $ and $ R $ specify their chiral charges.

Two products of auxiliary Majorana operators appear repeatedly in
the gauging construction and in the boundary constraints. We define
them with the factors ordered by increasing flavor index,
\begin{align}
  \Gamma_j
  &\equiv \psi_j^1\psi_j^2\psi_j^3\psi_j^4,
  &
  \tilde{\Gamma}_j
  &\equiv \tilde{\psi}_j^1\tilde{\psi}_j^2
          \tilde{\psi}_j^3\tilde{\psi}_j^4.
\end{align}
These operators are Hermitian, commute with each other, and square
to the identity. Their product gives the total fermion parity of the
auxiliary Majoranas at site $ j $,
\begin{align}
  \Gamma_j\tilde{\Gamma}_j
  = \prod_{I=1}^4 \bigl(i\tilde{\psi}_j^I\psi_j^I\bigr).
\end{align}

For each chirality $ X=L,R $, we write $ \boldsymbol{Q}_X $
for the vector of flavor charges and $ Q_X $ for their sum,
\begin{align}
  \boldsymbol{Q}_X
  &\equiv (Q_X^1,Q_X^2,Q_X^3,Q_X^4)^T,
  &
  Q_X &\equiv \sum_{I=1}^4 Q_X^I .
\end{align}
We choose the same spatial spin structure for all four flavors.
Before gauging, the eigenvalues of $ \boldsymbol{Q}_L $ and
$ \boldsymbol{Q}_R $ lie in $ \mathbb{Z}^4 $ in the Neveu--Schwarz
sector and in $ (\mathbb{Z}+\tfrac12)^4 $ in the Ramond sector.
In the next section, we gauge the diagonal left-moving fermion
parity $ (-1)^{F_L}=e^{i\pi Q_L} $, which changes the sign of
all four left-moving fermions.

\section{Gauging the chiral fermion parity symmetry} \label{sec:gauging} 
The chiral symmetry $(-1)^{F_L}$ has a mod $8$ anomaly in the continuum theory\cite{Fidkowski:2009dba,Ryu_2012,Qi:2012gjs,Seiberg:2023cdc}, and one Dirac fermion contributes $2$ to the $\mathbb{Z}_8$ anomaly. Thus, we can gauge $(-1)^{F_L}$ by taking four Dirac fermions\cite{Tong:2019bbk,BoyleSmith:2024qgx}. Similarly, we can gauge $e^{i\pi Q_L}$ by taking four copies of the fermionic Villain model.
This is possible because, in four copies of the fermionic Villain model, the chiral fermion parity $e^{i\pi Q_L}$ can be written as a product of mutually commuting local unitaries, in contrast to the staggered-fermion model, where the chiral fermion parity is realized as a one-site translation\cite{Banks:1975gq,Rahmani:2015nca,Seiberg:2023cdc,Chatterjee:2024gje}. In this section, we work on a periodic chain of $N$ sites.

\subsection{Gauging}
To gauge $\exp(i\pi Q_L)$, we need to write it as a product of mutually commuting local factors\cite{Seifnashri:2023dpa}. A natural candidate is
\begin{equation}
    U_j=\exp\left[-i\pi\sum_{I=1}^4\left(p_j^I+\frac{\tilde\phi_{j+\frac12}^I-\tilde\phi_{j-\frac12}^I}{2\pi}-\frac12\tilde{p}_{j+\frac12}^I\right)\right].
\end{equation}
These local factors commute with the Hamiltonian, but do not commute with each other\footnote{Each copy contributes $\exp(\frac{i\pi}{4})$. For four copies the product is $-1$, which can be removed by the Majorana dressing. For this choice of local factors, this is possible only when the number of copies is a multiple of four. See \cite{Okada:2025kie} for the appearance of such anticommuting local transformations in anomalous theories, and \cite{Lu:2026itw,Chavda:2026eeq} for the lattice anomaly of this $\mathbb{Z}_2$ symmetry.}:
\begin{equation}
    U_jU_{j+1}=-U_{j+1}U_j.
\end{equation}
Moreover, $U_j^2\ne1$ even on the physical Hilbert space:
\begin{equation}
    U_j^2\approx\tilde{\Gamma}_j\tilde{\Gamma}_{j+1},\quad\tilde{\Gamma}_j=\tilde\psi_j^1\tilde\psi_j^2\tilde\psi_j^3\tilde\psi_j^4,
\end{equation}
where the symbol $\approx$ means that this equation holds under the Gauss law constraints.

We can improve $U_j$ by dressing it with Majorana fermions:\footnote{When we consider the string $V_i \cdots V_j$, the intermediate fermion factors cancel:
\begin{align}
V_i\cdots V_j = (-i)^{j-i+1} S_i U_i \cdots U_jS_{j+1}^{-1}.
\end{align}
In other words, if we cut a line $(-1)^{F_L}$, we see the fermionic factor $S_j$ at the endpoints of the line.}
\begin{equation}
    \label{eq:gauge}
    V_j=-iS_jS_{j+1}^{-1}U_j,
\end{equation}
where
\begin{equation}
    S_j=\psi_j^1 \exp\left(-\frac{\pi}{4}i \tilde{\Gamma}_j\right).
\end{equation}
Then, the local factors $V_j$ commute with each other and satisfy\footnote{The product $V_1V_2\cdots V_N$ corresponds to $-(-1)^{F_L}$, so we take the $(-1)^{F_L}=-1$ sector in the gauging procedure. This may look odd, but it is consistent with the continuum theory. With the antiperiodic boundary condition, the product $V_1V_2\cdots V_N$ acquires an extra minus sign since $V_j$ contains the Majorana fermions at sites $j,j+1$. Therefore, we take $(-1)^{F_L}=+1$ in the antiperiodic boundary condition. The definition of $(-1)^{F_L}$ in the periodic boundary condition is just a convention in the continuum.}
\begin{align}
    V_j^2&=\tilde{\Gamma}_j\tilde{\Gamma}_{j+1}U_j^2=\prod_I(G_j^I)^{-1}G^I_{j+\frac12}\approx 1,\\
    \prod_{j=1}^NV_j&=-\exp\left(-i\pi\sum_IQ_L^I\right),
\end{align}
where
\begin{align}
    G_j^I&=\exp\left[i\left(2\pi p_j^I+\tilde\phi_{j+\frac12}^I-\tilde\phi_{j-\frac12}^I\right)\right]i\tilde\psi_j^I\psi_j^I,\\
    G_{j+\frac12}^I&=\exp\left(i\pi\tilde{p}_{j+\frac12}^I\right)i\psi_j^I\tilde\psi_{j+1}^I
\end{align}
are the Gauss law constraints.

We are now ready to gauge $\exp(i\pi\sum_IQ_L^I)$. The Gauss law constraints are transformed by $V_j$ as follows\footnote{We write $V_j:O\mapsto O'$ as a shorthand for $O'=V_jOV_j^{-1}$.}:
\begin{equation}
    V_j:\quad
    \begin{aligned}
        G_{j-\frac12}^I&\mapsto-\tilde{\Gamma}_jG_{j-\frac12}^I,&
        G_j^I&\mapsto\epsilon^I\tilde{\Gamma}_jG_j^I,\\
        G_{j+\frac12}^I&\mapsto-\epsilon^I\tilde{\Gamma}_{j+1}G_{j+\frac12}^I,&
        G_{j+1}^I&\mapsto\epsilon^I\tilde{\Gamma}_{j+1}G_{j+1}^I,\\
        G_{j+\frac32}^I&\mapsto\epsilon^IG_{j+\frac32}^I,
    \end{aligned}
\end{equation}
where $\epsilon^1=-1,\ \epsilon^2=\epsilon^3=\epsilon^4=+1$. The sign $\epsilon^I$ arises because we chose $\psi_j^1$ as the Klein factor in \eqref{eq:gauge}. Accordingly, the Gauss law constraints are modified to
\begin{align}
    \mathcal G_j^I&=\left(\frac{1+Z_j}{2}+\frac{1-Z_j}{2}\epsilon^I\tilde{\Gamma}_j\right)G_j^I,\\
    \mathcal G_{j+\frac12}^I&=\left(\frac{1+Z_j}{2}+\frac{1-Z_j}{2}\epsilon^I\right)\left(\frac{1+Z_{j+1}}{2}-\frac{1-Z_{j+1}}{2}\tilde{\Gamma}_{j+1}\right)G_{j+\frac12}^I,
\end{align}
where the Pauli operators $Z_j,X_j$ are $\mathbb{Z}_2$ gauge fields acting on a qubit at site $j$. The additional Gauss law for $\mathbb{Z}_2$ gauging is
\begin{equation}
    \hat V_j=V_jX_jX_{j+1}.
\end{equation}

The gauged Villain model has the same Hamiltonian as the original model but is subject to the modified Gauss law constraints $\mathcal G^I_j\approx\mathcal G^I_{j+\frac{1}{2}}\approx\hat V_j\approx1$. After modifying the Gauss law constraints, the relation $\hat V_j^2\approx1$ remains true:
\begin{equation}
    \label{eq:square-v-hat}
    \hat V_j^2=\prod_I(\mathcal{G}^I_j)^{-1}\mathcal{G}^I_{j+\frac12}.
\end{equation}

\subsection{Zero-mode quantization and spectrum}
\label{sec:gauging-zero-mode}
To derive the zero-mode quantization, we introduce new Majorana fermions
\begin{equation}
    \chi_j^I=\left(\frac{1+Z_j}{2}+\frac{1-Z_j}{2}\epsilon^I\right)\psi_j^I,\quad\tilde\chi_j^I=\left(\frac{1+Z_j}{2}+\frac{1-Z_j}{2}i\tilde{\Gamma}_j\right)\tilde\psi_j^I,
\end{equation}
which commute with $Z_j$ and obey the same anticommutation relations as $\psi_j^I,\tilde\psi_j^I$:
\begin{equation}
    \{\chi^I_j,\chi^J_k\}=\{\tilde\chi^I_j,\tilde\chi^J_k\}=2\delta^{IJ}\delta_{jk},\quad\{\chi^I_j,\tilde\chi^J_k\}=0.
\end{equation}
Thus, as in Appendix \ref{appendix:fock_basis}, we can take a basis $\ket{n;z},\ n_{j+\frac12}^I=\pm1,\ z_j=\pm1$ which satisfies
\begin{align}
    i\chi^I_j\tilde\chi^I_{j+1}\ket{n;z}&=n^I_{j+\frac12}\ket{n;z},\\
    i\tilde\chi^I_1\chi^I_1\ket{n;z}&=-\prod_{j=1}^N n_{j+\frac12}^I\ket{n\ \text{with}\ n^I_{\frac12},n^I_{\frac32}\ \text{flipped};z},\\
    i\tilde\chi^I_j\chi^I_j\ket{n;z}&=\ket{n\ \text{with}\ n^I_{j-\frac12},n^I_{j+\frac12}\ \text{flipped};z},\quad j=2,\dots,N,\\
    Z_j\ket{n;z}&=z_j\ket{n;z},
\end{align}
where $n^I_{\frac12}\equiv n^I_{N+\frac12}$.

The link Gauss law constraints can be written in terms of $\chi^I_j,\tilde\chi^I_j$ as follows:
\begin{equation}
    \mathcal G_{j+\frac12}^I=\eta(Z_{j+1})i\chi^I_j\tilde\chi^I_{j+1}\exp\left(i\pi\tilde{p}_{j+\frac12}^I\right),
\end{equation}
where $\eta(Z_j)=\frac{1+Z_j}{2}+i\frac{1-Z_j}{2}$ is a square root of $Z_j$. We denote the Hilbert space obtained by imposing the link Gauss law by $\mathcal{H}_\text{link}$. Since $\mathcal G_{j+\frac12}^I$ acts on $\ket{n;z}$ as multiplication by $\eta(z_{j+1})n_{j+\frac12}^I\exp(i\pi \tilde{p}_{j+\frac12}^I)$, $\tilde{p}_{j+\frac12}^I$ is related to $n_{j+\frac12}^I$ and $z_{j+1}$ in $\mathcal{H}_\text{link}$ as
\begin{equation}
    \tilde{p}_{j+\frac12}^I\in\begin{cases}
        2\mathbb{Z},&(n_{j+\frac12}^I,z_{j+1})=(+1,+1)\\
        2\mathbb{Z}+1,&(n_{j+\frac12}^I,z_{j+1})=(-1,+1)\\
        2\mathbb{Z}-1/2,&(n_{j+\frac12}^I,z_{j+1})=(+1,-1)\\
        2\mathbb{Z}+1/2,&(n_{j+\frac12}^I,z_{j+1})=(-1,-1)
    \end{cases}.
\end{equation}
We can label the states in $\mathcal{H}_\text{link}$ by $(p^I_j,\tilde{p}^I_{j+\frac{1}{2}})$. Since $z_{j+1}$ is shared by all four copies, whether $\tilde{p}^I_{j+\frac{1}{2}}$ is in $\mathbb{Z}$ or $\mathbb{Z}+\frac{1}{2}$ does not depend on $I$.

The site Gauss law
\begin{equation}
    \mathcal G_j^I=\eta(Z_j)^{-1}i\tilde\chi^I_j\chi^I_j\exp\left[i\left(2\pi p_j^I+\tilde\phi_{j+\frac12}^I-\tilde\phi_{j-\frac12}^I\right)\right]
\end{equation}
and $\hat V_j$ leave $p^I_j$ unchanged and act on the eigenvalue labels $\tilde{p}^I_{j+\frac{1}{2}}$ as follows:
\begin{align}
    \mathcal G_j^I&:\tilde{p}^I_{j+\frac{1}{2}}\mapsto \tilde{p}^I_{j+\frac{1}{2}}+1,\quad \tilde{p}^I_{j-\frac{1}{2}}\mapsto \tilde{p}^I_{j-\frac{1}{2}}-1,\\
    \hat V_j&:\tilde{p}^I_{j+\frac{1}{2}}\mapsto \tilde{p}^I_{j+\frac{1}{2}}-\frac{1}{2},\quad \tilde{p}^I_{j-\frac{1}{2}}\mapsto \tilde{p}^I_{j-\frac{1}{2}}+\frac{1}{2}.
\end{align}
We can therefore put all $\tilde{p}^I_{j+\frac{1}{2}}$ except $\tilde{p}^I_{\frac{1}{2}}$ in $\mathbb{Z}$ by acting with $\hat V_2,\hat V_3,\dots,\hat V_N$. The holonomy $h=\prod_jZ_j$ is preserved by $\hat V_j$, so $\tilde{p}^I_{\frac{1}{2}}\in\mathbb{Z}$ in the $h=+1$ sector and $\tilde{p}^I_{\frac{1}{2}}\in\mathbb{Z}+\frac{1}{2}$ in the $h=-1$ sector. We can then set all $\tilde{p}^I_{j+\frac{1}{2}}$ except $\tilde{p}^I_{\frac{1}{2}}$ to zero by acting with $\mathcal G_2^I,\mathcal G_3^I,\dots,\mathcal G_N^I$. Since $Q_w^I=\sum_j\tilde{p}^I_{j+\frac{1}{2}}$ is preserved by $\hat V_j,\mathcal G^I_j$, the resulting number $\tilde{p}^I_{\frac{1}{2}}$ is equal to $Q_w^I$.

The combinations of $\mathcal G_j^I,\hat V_j$ that leave all $\tilde{p}^I_{j+\frac{1}{2}}$ unchanged are generated by
\begin{equation}
    \prod_{j=1}^N\mathcal G_j^I,\quad\prod_{j=1}^N\hat V_j,\quad \hat V_j^2\prod_{I=1}^4\mathcal G_j^I.
\end{equation}
The product $\prod_j\mathcal G_j^I$ acts on the states as
\begin{equation}
    -e^{2\pi iQ_m^I}\prod_{j=1}^N\eta(z_{j+1})^{-1}n_{j+\frac12}^I=-e^{2\pi iQ_m^I}e^{i\pi Q_w^I}=-e^{2\pi iQ_R^I},
\end{equation}
which imposes $Q_R^I\in\mathbb{Z}+\frac{1}{2}$. The product $\prod_j\hat V_j=-\exp(-i\pi\sum_IQ_L^I)$ imposes
\begin{equation}
    \sum_{I=1}^4 Q_L^I\in2\mathbb{Z}+1.
\end{equation}
The remaining products $\hat V_j^2\prod_{I=1}^4\mathcal G_j^I$ act trivially on $\mathcal{H}_\text{link}$ from \eqref{eq:square-v-hat}, so they impose no further condition. To summarize, the zero modes are quantized as
\begin{align}
    \label{eq:zero-mode-periodic}
    \bm Q_L&\in\mathbb{Z}^4\cup\left(\mathbb{Z}+\frac{1}{2}\right)^4\quad\text{with}\quad\sum_{I=1}^4 Q_L^I\in2\mathbb{Z}+1,\\
    \bm Q_R&\in\left(\mathbb{Z}+\frac{1}{2}\right)^4.
\end{align}

With the antiperiodic boundary condition, since $\psi^I_{N+1}=-\psi^I_1,\tilde\psi^I_{N+1}=-\tilde\psi^I_1$, both $\mathcal G_{N+\frac12}^I$ and $\hat V_N$ acquire an extra minus sign. Therefore, the zero-mode quantization is
\begin{align}
    \bm Q_L&\in\mathbb{Z}^4\cup\left(\mathbb{Z}+\frac{1}{2}\right)^4\quad\text{with}\quad\sum_{I=1}^4 Q_L^I\in2\mathbb{Z},\\
    \bm Q_R&\in\mathbb{Z}^4.
\end{align}

We now show that gauging affects the spectrum only through the quantization of the zero modes. The Villain Hamiltonian \eqref{eq:villain-hamiltonian} of each copy is expressed in terms of the gauge-invariant operators $m_j,w_{j+\frac12}$. The Hamiltonian is diagonalized in Appendix \ref{appendix:p-bc}. Since $m_j,w_{j+\frac12}$ remain gauge-invariant after gauging, this Hamiltonian expression is valid even after gauging. The only difference is the zero-mode quantization. The zero-mode Hamiltonian is
\begin{equation}
    H_\text{zero}=\sum_{I=1}^4\frac{(Q_L^I)^2+(Q_R^I)^2}{2N}.
\end{equation}
Before gauging, $\bm Q_L$ takes values in $(\mathbb{Z}+\frac{1}{2})^4$ with the periodic boundary condition. The quantization of $\bm Q_L$ after gauging is \eqref{eq:zero-mode-periodic}, which has the same Hamiltonian spectrum as before gauging, thanks to the triality relation. This agrees with the result of gauging in the continuum\cite{Tong:2019bbk,BoyleSmith:2024qgx}.

\subsection{Gauge-invariant fermions}
Not all of the local fermions in \eqref{eq:local-fermions} remain gauge invariant after gauging. The right-moving fermions $\Psi_{R,j}^2,\Psi_{R,j}^3,\Psi_{R,j}^4$ remain gauge invariant. Since $V_j$ contains the Majorana fermion bilinear $\psi_j^1\psi^1_{j+1}$ of the first copy, $Z_j\Psi_{R,j}^1$ is gauge invariant instead of $\Psi_{R,j}^1$.

The left-moving fermions $\Psi_{L,j}^I$ have $\sum_IQ_L^I=\pm1$, so they anticommute with the product of Gauss law constraints $\prod_j\hat V_j=-\exp(-i\pi\sum_IQ_L^I)$. This means that no local dressing can make $\Psi_{L,j}^I$ gauge invariant. A pair of left-moving fermions becomes gauge invariant when they are joined by a Wilson line:
\begin{equation}
    \Psi_{L,j}^IZ_j^{\delta_{I1}}Z_{j+1}\cdots Z_kZ_k^{\delta_{J1}}\Psi^J_{L,k}.
\end{equation}

After gauging, instead of $\Psi^I_{L,j}$, we have gauge-invariant local fermions with half-integer $Q_L$ charges:
\begin{equation}
    \Psi_{S,j}^a =X_jZ_j^{1-\delta_{a1}}\psi_j^1e^{i\pi\tilde{\Gamma}_j/4}\tilde\psi_j^1\tilde\psi_j^a (\tilde{\Gamma}_j)^{1 - \delta_{a1}} \exp\left(i \sum_{I=1}^4H_{aI}\left(\frac{\phi_j^I}{2}-\tilde\phi^I_{j-\frac12}\right)\right), \label{eq:localspinor}
\end{equation}
where $H$ is the normalized Hadamard matrix
\begin{equation}
    H=\frac{1}{2}\begin{pmatrix}
        1 & 1 & 1 & 1\\
        1 & 1 & -1 & -1\\
        1 & -1 & 1 & -1\\
        1 & -1 & -1 & 1
    \end{pmatrix},
\end{equation}
whose component $H_{aI}$ is the $Q_L^I$ charge of $\Psi_{S,j}^a$. These are four of the eight weights of the spinor representation\cite{Maldacena:1995pq,Tong:2019bbk}; the other four are carried by $\Psi_{S,j}^{a\dagger}$.

\section{Chiral triality operator}
\label{sec:TrialityOp}
In this section, we construct the non-invertible triality operator $D_L$.
As we saw in Section~\ref{sec:gauging}, the spectrum of the $(-1)^{F_L}$ gauged theory is the same as that of the original theory.
Moreover, the charge lattices of 
\begin{align}
\widehat{\bm{Q}}_L = H \bm{Q}_L, \qquad \widehat{\bm{Q}}_R =  \bm{Q}_R, \label{eq:hatcharge}
\end{align}
are also the same as those of the original theory.
Therefore, we expect to construct the non-invertible triality transformation operator in the four-fermion Villain lattice model.
In the following, we construct an operator that realizes \eqref{eq:hatcharge} on the lattice in the NS sector.  

\subsection{Construction of the chiral triality operator}
First we note that the action of the Hadamard matrix $H$ is nothing but the reflection across the hyperplane perpendicular to $\bm{e} = \frac{1}{2} (-1,1,1,1)^T$:
\begin{align}
H = 1 - 2 \bm{e} \bm{e}^T. 
\end{align}
This means that the triality transformation is chiral charge conjugation along the $\bm{e}$ axis.
In other words,  the triality transformation is the fermionic T-duality \cite{Lu:2026itw} but along the $\bm{e}$ direction.
To shorten the expressions, we use the notation 
\begin{align}
X ^{\bm{e}} = \bm{e}\cdot \bm{X}
\end{align}
for the four-dimensional vectors $\bm{X}$.

The construction parallels that of the fermionic T-duality operator
\eqref{eq:fermionic-T-duality} in Section~\ref{sec:review}.
Here the charge $Q_L^{\bm e}$ along $\bm e$ can take half-integer values
even in the Neveu--Schwarz sector. The projection onto integer
$Q_L^{\bm e}$ makes the chiral triality operator non-invertible.
Using $W_0^L$ and $P_m^L$ for the corresponding four-copy operators,
we write the one-site translation in the $\bm e$ direction as
\begin{align}
D_L= \frac{1 + (-1)^{Q_L}}{2}W_0^L e^{-i \pi (\Phi_1^{\bm{e}})^2}e^{-i \pi (\Phi_2^{\bm{e}})^2} \cdots e^{-i \pi (\Phi_{2N-1}^{\bm{e}})^2},
\end{align}
where, in terms of the left-moving fermions in \eqref{eq:local-fermions},
\begin{align}
W_0^L = \sum_{m \in \mathbb{Z}} \Big[ (\Psi_{L,0}^{1})^{\dagger}\Psi_{L,0}^{2}\Psi_{L,0}^{3}\Psi_{L,0}^{4}\Big]^{-m}  P_m ^L.
\end{align}
The four-fermion product has $Q_L^{\bm e}$ charge $2$, so its power $-m$ sends charge $m$ to $-m$. Here $P_m^L$ is the projection operator in the $Q_L^{\bm{e}} = m$ sector 
\begin{align}
P_m^L = \frac{1}{4\pi} \int_0^{4\pi}d\theta e^{i \theta(Q_L^{\bm{e}} -m)}.
\end{align}
This operator $D_L$ gives the one-site translation for the staggered boson operator in the $\bm{e}$ direction. 
\begin{align}
D_L \Phi^{\bm{e}}_{\ell} = - \Phi^{\bm{e}}_{\ell+1}D_L.
\end{align}
More explicitly,
\begin{align}
D_L\bm{\Phi}_{\ell} =  \bigg[\frac{1 +H}{2} \bm{\Phi}_{\ell} - \frac{1 -H}{2}\bm{\Phi}_{\ell+1} \bigg] D_L.
\end{align}
We define the Fourier modes by
\begin{align}
\Pi_{k}^I = \frac{1}{\sqrt{2N}}\sum_{\ell=1}^{2N} e^{2\pi i k\ell/(2N)}\Phi_{\ell}^I.
\end{align}
In momentum space, the triality operator acts as
\begin{align}
D_L \bm{\Pi}_k = \bigg[\frac{1 +H}{2} \bm{\Pi}_{k} - e^{-\frac{2\pi i k}{2N}}\frac{1 -H}{2}\bm{\Pi}_{k} \bigg] D_L.
\end{align}
The uniform and alternating sums of $\bm{\Phi}_\ell$ give
$\bm{\Pi}_0=\bm{Q}_L/\sqrt{N}$ and $\bm{\Pi}_N=\bm{Q}_R/\sqrt{N}$, respectively.
The resulting transformation of the chiral charges agrees with the continuum relation
\begin{align}
D _L \bm{Q}_L = (H \bm{Q}_L)D_L, \qquad D _L \bm{Q}_R = \bm{Q}_RD_L.
\end{align}

\subsection{Mapping fermions to twist operators}
To see the chiral triality operator we constructed is correct, we check that the triality operator maps the fermion bilinears to the twist line operators.
For a non-wrapping interval $i<j$, the following identities hold on the physical Hilbert space:
\begin{align}
\label{eq:spinor-fermions}
D_L \Psi_{L,i-\frac12}^a \Psi_{L,j-\frac12}^b = -2 e_b\,e^{i\pi/4} \big[e^{-2\pi i e_a p_i^{\bm e}}\mathcal S_i^a\big] V_i\cdots V_{j-1} \big[e^{-2\pi i e_b p_j^{\bm e}}\mathcal S_j^b\big]D_L.
\end{align}
and
\begin{align}
D_L (\Psi_{L,i-\frac12}^a)^\dagger \Psi_{L,j-\frac12}^b = 4e_a e_b\, \big[(\mathcal S_i^a)^\dagger e^{2\pi i e_a p_i^{\bm e}}\big] V_i\cdots V_{j-1} \big[e^{-2\pi i e_b p_j^{\bm e}}\mathcal S_j^b\big]D_L.
\end{align}

Here $e_a$ denotes the $a$th component of $\bm e$, and we define
\begin{align}
\mathcal S_\ell^a = S_\ell^{-1}\tilde{\psi}_\ell^1\tilde{\psi}_\ell^a(\tilde{\Gamma}_\ell)^{1-\delta_{a1}} \exp\!\left[i\sum_{I=1}^4 H_{aI}\left(\frac{\phi_\ell^I}{2}-\tilde\phi_{\ell-\frac12}^I\right)\right].
\end{align}
With this choice of endpoint phases, the gauged spinor in \eqref{eq:localspinor} is $\Psi_{S,j}^a=X_j Z_j^{1-\delta_{a1}}\mathcal S_j^a$.
The spinor operator is in the twisted sector in the original theory and attached to the $\mathbb{Z}_2$ line operator $V_i \cdots V_{j-1}$.
Only after attaching these chiral fermion-parity line operators is the spinor operator gauge invariant in the original theory.

The additional factor
\begin{align}
e^{\pm 2\pi i e_a p_i^{\bm{e}}}
\end{align}
is understood as the translation in the $\bm{e}$ direction\footnote{In the fermionic Villain model, we have the ``pumping" relation 
\begin{align}
\Psi_{L,j-\frac{1}{2}}^{\dagger}\Psi_{L,j} =  -i e^{2\pi i p_j}.
\end{align}
Therefore, on the physical Hilbert space, $\Psi_{L,j}=-i\Psi_{L,j-\frac{1}{2}}e^{2\pi i p_j}$. The momentum exponential implements a half translation of the fermion.
In our case, the fermions should be translated in the ``$\bm{e}$ direction by a half site", but we do not have a simpler representation than multiplying by the factor $e^{\pm 2\pi i e_a p_i^{\bm{e}}}$ in the $\bm{e}$ direction. }.

The momentum factors $e^{\pm 2\pi i e_a p_i^{\bm e}}$ and
$e^{\pm 2\pi i e_b p_j^{\bm e}}$ are separately gauge invariant.
Omitting them from the string with the conjugate spinor at the left endpoint gives
\begin{align}
    (\mathcal S_i^a)^\dagger V_i \cdots V_{j-1} \mathcal S_j^b.
\end{align}
The transformation laws of the endpoint operators and the factors $V_k$
confirm directly that this string is gauge invariant. The two endpoints carry spinor
weights, with $Q_L^I$ charges $-H_{aI}$ and $H_{bI}$, respectively.

\section{Fidkowski--Kitaev interaction}
\label{sec:SMG}
The Maldacena--Ludwig boundary condition is understood as the interface between the critical phase and a symmetrically gapped phase.
To construct the Maldacena--Ludwig boundary condition, in this section we study the symmetric mass generation for four fermionic Villain models, following the pioneering work of Fidkowski and Kitaev\cite{Fidkowski:2009dba} and its application to the symmetric mass generation without breaking the chiral fermion parity\cite{Ryu_2012,Tong:2019bbk,BenTov:2014eea}.

First we note that in the continuum, the Fidkowski--Kitaev interactions are dual to the $SO(8)$ Gross--Neveu model by triality transformations \cite{Fidkowski:2009dba}.
Therefore we first consider the modified Villain version of the $SO(8)$ Gross--Neveu interactions $H_{\text{GN}}$ and then derive the modified Villain version of Fidkowski--Kitaev interaction $H_{FK}$ by
\begin{align}
D _LH_{\text{GN}} =  H_{FK} D _L. \label{eq:FK-right-intertwining}
\end{align}

\subsection{Gross--Neveu interactions}

Following the bosonization of the Gross--Neveu theory \cite{BenTov:2014eea}, we define the Gross--Neveu interaction by 
\begin{align}
H_{\text{GN}} = -g \sum_{i = 1}^{N} \sum_{I<J}^4 \cos (2\tilde{\phi}_{i+\frac12}^I) \cos (2\tilde{\phi}_{i+\frac12}^J).
\end{align}
In the limit $g\to \infty$, the potential is minimized at 
\begin{align}
&\cos (2\tilde{\phi}_{i+\frac12}^1) = \cos (2\tilde{\phi}_{i+\frac12}^2) = \cos (2\tilde{\phi}_{i+\frac12}^3) = \cos (2\tilde{\phi}_{i+\frac12}^4) = 1 \notag \\
\text{or} \quad & \cos (2\tilde{\phi}_{i+\frac12}^1) = \cos (2\tilde{\phi}_{i+\frac12}^2) = \cos (2\tilde{\phi}_{i+\frac12}^3) = \cos (2\tilde{\phi}_{i+\frac12}^4) = -1.
\end{align}
The link Gauss operator $G_{i+\frac12}^I=e^{i\pi\tilde p_{i+\frac12}^I}i\psi_i^I\tilde{\psi}_{i+1}^I$ shifts $\tilde{\phi}_{j+\frac12}^J$ by $\pi\delta_{ij}\delta^{IJ}$. The site operator $G_i^I=e^{i(2\pi p_i^I+\tilde\phi_{i+\frac12}^I-\tilde\phi_{i-\frac12}^I)}i\tilde{\psi}_i^I\psi_i^I$ leaves every $\tilde\phi_{j+\frac12}^J$ invariant. Thus both Gauss operators preserve each vacuum.
At this level we have two choices of vacua at each link and have degeneracy of $2^N$.
However once we include the kinetic term that gives the Ising-like coupling, we obtain  two degenerate vacua with 
\begin{align}
&\cos (2\tilde{\phi}_{i+\frac12}^1) = \cos (2\tilde{\phi}_{i+\frac12}^2) = \cos (2\tilde{\phi}_{i+\frac12}^3) = \cos (2\tilde{\phi}_{i+\frac12}^4) = 1 \quad \text{for all } i \notag \\
\text{or} \quad & \cos (2\tilde{\phi}_{i+\frac12}^1) = \cos (2\tilde{\phi}_{i+\frac12}^2) = \cos (2\tilde{\phi}_{i+\frac12}^3) = \cos (2\tilde{\phi}_{i+\frac12}^4) = -1 \quad  \text{for all } i.
\end{align}
See the detail in Appendix \ref{sec:FKdetail}.

The chiral fermion parity acts on $\tilde{\phi}_{j+\frac12}^I$ as
$(-1)^{Q_L}\tilde{\phi}_{j+\frac12} ^I(-1)^{Q_L} = \tilde{\phi}_{j+\frac12}^I + \frac{\pi}{2}$ and exchanges two vacua.
Therefore the ground state of the Gross--Neveu Hamiltonian breaks the chiral fermion parity $(-1)^{Q_L}$.

\subsection{Triality relations}
We first define the triality transformation between $\bm{8}_v$ and $\bm{8}_c$: 
\begin{align}
H' = \frac{1}{2}\begin{pmatrix}
-1 & 1 & 1 & 1 \\
 1 & -1 & 1 & 1 \\
 1 & 1 & -1 & 1 \\
 1 & 1 & 1 & -1
\end{pmatrix} = \begin{pmatrix}
\bm{e}_1^T \\ \bm{e}_2^T \\ \bm{e}_3^T \\ \bm{e}_4^T
\end{pmatrix}.
\end{align}
The first row is $\bm{e}_1^T=\bm{e}^T$, the Dirichlet direction in \eqref{eq:flavor-rotation}. In this basis the link fields are
\begin{align}
\begin{pmatrix}
\Theta_{j+\frac12}^1 \\ \Theta_{j+\frac12}^2 \\ \Theta_{j+\frac12}^3 \\ \Theta_{j+\frac12}^4
\end{pmatrix} 
= 2H' \begin{pmatrix}
\tilde{\phi}_{j+\frac12}^1 \\ \tilde{\phi}_{j+\frac12}^2 \\ \tilde{\phi}_{j+\frac12}^3 \\ \tilde{\phi}_{j+\frac12}^4
\end{pmatrix}  =  \begin{pmatrix}
-\tilde{\phi}_{j+\frac12}^1 + \tilde{\phi}_{j+\frac12}^2 + \tilde{\phi}_{j+\frac12}^3 + \tilde{\phi}_{j+\frac12}^4 \\
\tilde{\phi}_{j+\frac12}^1 - \tilde{\phi}_{j+\frac12}^2 + \tilde{\phi}_{j+\frac12}^3 + \tilde{\phi}_{j+\frac12}^4 \\
\tilde{\phi}_{j+\frac12}^1 + \tilde{\phi}_{j+\frac12}^2 - \tilde{\phi}_{j+\frac12}^3 + \tilde{\phi}_{j+\frac12}^4 \\
\tilde{\phi}_{j+\frac12}^1 + \tilde{\phi}_{j+\frac12}^2 + \tilde{\phi}_{j+\frac12}^3 - \tilde{\phi}_{j+\frac12}^4
\end{pmatrix}.
\end{align}
Then we have the relation \footnote{This is the lattice version of the triality invariance of the $SO(8)$ Gross--Neveu model \cite{Shankar:1979bv,Witten:1983ymv}, where the Hamiltonian (or Lagrangian) takes the same form when we use the spinor-representation fermions in twisted sectors. }
\begin{align}
 \sum_{I<J}^4 \cos (2\tilde{\phi}_{j+\frac12}^I) \cos (2\tilde{\phi}_{j+\frac12}^J) =  \sum_{I<J}^4 \cos (\Theta_{j+\frac12}^I) \cos (\Theta_{j+\frac12}^J) .\label{eq:RootTriality}
\end{align}
We have the intertwining relations 
\begin{align}
D_L e^{i (\Theta^1_{j+\frac12} \pm \Theta^I_{j+\frac12})} = \tilde{\Gamma}_{j+1} e^{i A_{j+1} \pm i \Theta^I_{j+\frac12}} D_L, \qquad I=2,3,4, \notag \\
D_L e^{i (\Theta^I_{j+\frac12} \pm \Theta^J_{j+\frac12})} = e^{i (\Theta^I_{j+\frac12} \pm \Theta^J_{j+\frac12})} D_L, \qquad I,J=2,3,4,
\label{eq:VertexMap}
\end{align}
where 
\begin{align}
A_j = \bm{e}\cdot \bm{\phi}_j = \frac{- \phi_j^1 + \phi_j^2 + \phi_j^3 + \phi_j^4}{2}.
\end{align}
Schematically, we have $D_L e^{i \Theta^1_{j+\frac12}} = \tilde{\Gamma}_{j+1} e^{i A_{j+1}} D_L$, although $e^{i \Theta^1_{j+\frac12}}$ itself is not gauge invariant.

\subsection{Fidkowski--Kitaev  interactions}
First, using the relation \eqref{eq:RootTriality}, the Gross--Neveu interaction is written as 
\begin{align}
H_{\text{GN}} = -g \sum_{i = 1}^{N} \sum_{2\le I<J\le4} \cos (\Theta_{i+\frac12}^I) \cos (\Theta_{i+\frac12}^J) -g  \sum_{i = 1}^{N}  \cos (\Theta_{i+\frac12}^1) \sum_{I=2}^4 \cos (\Theta_{i+\frac12}^I). 
\end{align}
Then using the commutation relation \eqref{eq:VertexMap}, we obtain 
\begin{align}
D_L H_{\text{GN}} = -g \sum_{i=1}^N \Big[
\sum_{2\le I<J\le4} \cos (\Theta_{i+\frac12}^I) \cos (\Theta_{i+\frac12}^J)
+ \tilde{\Gamma}_{i+1} \cos A_{i+1} \sum_{I=2}^4 \cos (\Theta_{i+\frac12}^I) \Big] D_L.
\end{align}
Then, we obtain the Fidkowski--Kitaev Hamiltonian for four fermionic Villain models as 
\begin{align}
H_{FK} = -g \sum_{i = 1}^{N} \sum_{2\le I<J\le4} \cos (\Theta_{i+\frac12}^I) \cos (\Theta_{i+\frac12}^J) -g  \sum_{i = 1}^{N}  \tilde{\Gamma}_{i+1} \cos (A_{i+1}) \sum_{I=2}^4 \cos (\Theta_{i+\frac12}^I). 
\end{align}
The second interaction term is the same as that obtained in \cite{Sule:2013qla}, but we have to keep the Klein factor $\tilde{\Gamma}_{i+1}$.
In the limit $g\to \infty$, the minima of the potential is achieved by 
\begin{align}
&\cos (\Theta_{i+\frac12}^2)  = \cos (\Theta_{i+\frac12}^3) = \cos (\Theta_{i+\frac12}^4) = \tilde{\Gamma}_{i+1} \cos A_{i+1} = 1, \notag \\  
\text{or} \quad & \cos (\Theta_{i+\frac12}^2)  = \cos (\Theta_{i+\frac12}^3) = \cos (\Theta_{i+\frac12}^4) = \tilde{\Gamma}_{i+1} \cos A_{i+1} = -1.
\end{align}
Contrary to the Gross--Neveu Hamiltonian, two minima are connected by gauge transformations.
For example, the Gauss law constraint $G_{j+\frac12}^1 = e^{i\pi \tilde{p}_{j+\frac12}^1 } i \psi_j^1 \tilde{\psi}_{j+1}^1$ flips the signs as 
\begin{align}
&G_{j+\frac12}^1  \cos (\Theta_{j+\frac12}^I) (G_{j+\frac12}^1)^{-1} = \cos(\Theta_{j+\frac12}^I + \pi) = - \cos(\Theta_{j+\frac12}^I ) \notag \\
&G_{j+\frac12}^1  \tilde{\Gamma}_{j+1} (G_{j+\frac12}^1)^{-1} = - \tilde{\Gamma}_{j+1}.
\end{align}
The complete analysis of the ground state including the remaining kinetic terms is given in Appendix \ref{sec:FKdetail}.

The chiral fermion parity $(-1)^{Q_L}$ acts on bosons by $(-1)^{Q_L}\phi_j ^I(-1)^{Q_L} = \phi_j^I- \pi $ and $(-1)^{Q_L}\tilde{\phi}_{j+\frac12} ^I(-1)^{Q_L} = \tilde{\phi}_{j+\frac12}^I + \frac{\pi}{2}$ and hence 
\begin{align}
&(-1)^{Q_L}\Theta_{j+\frac12} ^I(-1)^{Q_L}  = \Theta_{j+\frac12}^I + \pi \notag \\
&(-1)^{Q_L}A_j (-1)^{Q_L}  = A_j - \pi.
\end{align}
Therefore the vacuum does not break the chiral fermion parity $(-1)^{Q_L}$.

There is a second natural lattice realization of the Fidkowski--Kitaev
interaction. In \eqref{eq:FK-right-intertwining}, we obtained $H_{FK}$
from $D_L H_{\text{GN}}=H_{FK}D_L$. We can also impose the
intertwining relation in the opposite direction,
\begin{align}
    D_L H_{FK}^{<} = H_{\text{GN}} D_L.
\end{align}
In addition to \eqref{eq:VertexMap}, we find
\begin{align}
    D_L \Gamma_j e^{i(A_j \pm \Theta^I_{j+\frac12})}
    = e^{i(\Theta^1_{j+\frac12} \pm \Theta^I_{j+\frac12})} D_L,
    \qquad I=2,3,4.
\end{align}
This gives
\begin{align}
    H_{FK}^{<}
    = -g \sum_j \Big[
    \sum_{2\le I<J\le4}\cos(\Theta^I_{j+\frac12})\cos(\Theta^J_{j+\frac12})
    + \Gamma_j \cos A_j
    \sum_{I=2}^4 \cos(\Theta^I_{j+\frac12})\Big].
    \label{eq:FK-left}
\end{align}
The two interactions couple each link to opposite endpoints.
For the link $j+\tfrac12$, $H_{FK}$ involves
$\tilde{\Gamma}_{j+1}\cos A_{j+1}$ at the right endpoint,
whereas $H_{FK}^{<}$ involves $\Gamma_j\cos A_j$ at the left endpoint.
This relative shift reflects the action of two successive chiral triality
transformations on the staggered bosons,
$D_L^2\Phi_\ell^{\bm e}=\Phi_{\ell+2}^{\bm e}D_L^2$.
Two staggered sites correspond to one site of the original lattice.

\subsection{Maldacena--Ludwig wall from symmetric mass generation}
We now construct the Maldacena--Ludwig boundary condition by introducing
the Fidkowski--Kitaev interaction on a half-line. We use the left-endpoint
interaction \eqref{eq:FK-left} and restrict the sum to $j\leq 0$,
\begin{align}
\label{eq:fk-wall-potential}
H_{FK}^{<0} = - g \sum_{j = - \infty}^{0}  \sum_{2\le I<J\le4} \cos (\Theta_{j+\frac12}^I) \cos (\Theta_{j+\frac12}^J) -g  \sum_{j = -\infty}^{0}  \Gamma_{j} \cos (A_{j}) \sum_{I=2}^4 \cos (\Theta_{j+\frac12}^I),
\end{align}
and take the strong-coupling limit $g\to\infty$.
We study the variables at site $1$ and on link $\tfrac12$. In this limit, the sites $j\leq 0$ and the links to the left of $\tfrac12$ decouple.

Because of the potential, we have 
\begin{align}
\cos (\Theta_{j+\frac12}^2)  = \cos (\Theta_{j+\frac12}^3)  = \cos (\Theta_{j+\frac12}^4)  = \Gamma_{j} \cos A_{j} = \pm 1, \qquad \text{for} \qquad j \le 0.
\end{align}
We can choose the gauge 
\begin{align}
\Theta_{j+\frac12}^2 =\Theta_{j+\frac12}^3  =\Theta_{j+\frac12}^4 =0, \quad A_j = 0 \quad \text{and}\quad   \Gamma_j = 1, \qquad \text{for} \qquad j \le 0. \label{eq:GaugeHalfFK}
\end{align}
We still have the rotor degree of freedom $\Theta_{\frac12}^1$ and the Hamiltonian near $j=0$ is 
\begin{align}
H =   \frac{1}{4}\bigg[\tilde{p}_{\frac12}^{\bm{e}} - \frac{A_1}{2\pi} \bigg]^2+ \sum_{j = 1}^{\infty} \bigg[ \bm{p}_j^2 + \frac{1}{4} \Big( \tilde{\bm{p}}_{j+\frac12} - \frac{\bm{\phi}_{j+1} - \bm{\phi}_j}{2\pi}\Big)^2 \bigg],
\end{align}
with the Gauss law constraints 
\begin{align}
& e^{2\pi i \tilde{p}_{\frac12}^{\bm{e}}} \tilde{\Gamma}_1 = 1, \notag \\
&G_j^I= 1 , \qquad G_{j+\frac12}^I = 1, \qquad \text{for} \qquad j \ge 1.
\end{align}
The first constraint comes from the product $e^{2\pi i \tilde{p}_{\frac12}^{\bm{e}}}\Gamma_0 \tilde{\Gamma}_1 = 1 = (G_{\frac12}^1)^{-1}G_{\frac12}^2 G_{\frac12}^3 G_{\frac12}^4$ together with $\Gamma_0 = 1$ after solving the Fidkowski--Kitaev potential term at site $j=0$.

Since the ground state of the Fidkowski--Kitaev interaction is unique and preserves the chiral fermion parity $(-1)^{F_L}$, the lattice Maldacena--Ludwig boundary condition  should also preserve $(-1)^{F_L}$.
To keep the gauge in \eqref{eq:GaugeHalfFK}, we have to combine the gauge transformation into the chiral fermion parity:
\begin{align}
&(-1)^{F_L} \times \prod_{j\le 0} \big[(G_j^1)^{-1}(G_{j+\frac12}^1)^{-1} \big] \notag \\
&= \Big(\prod_{j\le 0} \big[(G_j^1)^{-1}(G_{j+\frac12}^1)^{-1} \big] V_j\Big) \prod_{j\ge 1}V_j \notag \\
&= \exp\Big( -i\pi \sum_{j\le 0}\big[2(\bm{e}_2 + \bm{e}_3 + \bm{e}_4) \cdot \bm{q}_j - \bm{e}\cdot \tilde{\bm{p}}_{j+\frac12}\big] \Big)  \psi_1^1 \tilde{\psi}_1^1 e^{\frac{i\pi}{4}\tilde{\Gamma}_1} \prod_{j\ge 1}V_j.
\end{align}
Here $\bm q_j=\bm p_j+(\tilde{\bm\phi}_{j+\frac12}-\tilde{\bm\phi}_{j-\frac12})/(2\pi)$. Using the solution of the symmetric mass generation with the gauge-fixing condition in \eqref{eq:GaugeHalfFK} and setting the rotor momentum to be $0$ as in Appendix~\ref{sec:FKdetail}, we get 
\begin{align}
(-1)^{F_L} = e^{i \pi \bm{e} \cdot \tilde{\bm{p}}_{\frac12}} \psi_1^1 \tilde{\psi}_1^1 e^{\frac{i\pi}{4}\tilde{\Gamma}_1} \prod_{j\ge 1}V_j.
\end{align}
We should include the boundary term 
\begin{align}
C_1 = e^{i \pi \bm{e} \cdot \tilde{\bm{p}}_{\frac12}} \psi_1^1 \tilde{\psi}_1^1 e^{\frac{i\pi}{4}\tilde{\Gamma}_1},
\end{align}
to the string of $V_j = -i \psi_j^1 \psi_{j+1}^1 e^{-\frac{i\pi}{4} (\tilde{\Gamma}_j - \tilde{\Gamma}_{j+1})} U_j$.

\subsubsection{Further fixing the gauge at the boundary}

The solution of the constraint $e^{2\pi i \tilde{p}_{\frac12}^{\bm{e}}} \tilde{\Gamma}_1 = 1$ is 
\begin{align}
\tilde{p}_{\frac12}^{\bm{e}} =  \frac{k}{2} , \qquad \tilde{\Gamma}_1 = (-1)^k , \qquad k \in \mathbb{Z}.
\end{align}
Noting that the Gauss law $G_1^{1}$ at the site $j=1$ changes $G_1^{1} \tilde{p}_{\frac12}^{\bm{e}}(G_1^{1} )^{-1} = \tilde{p}_{\frac12}^{\bm{e}} -  \frac{1}{2}$ and $G_1^{1} A_1(G_1^{1} )^{-1} = A_1-\pi$, we can fix the gauge 
\begin{align}
\tilde{p}_{\frac12}^{\bm{e}} = 0 , \qquad \tilde{\Gamma}_1 = 1, \qquad \text{with the shift} \quad A _1 \to A_1-k\pi.
\end{align}
In this gauge, the other generators of the Gauss law constraints are $\hat{G}_1^a = G_1^1 G_1^a$, for $a=2,3,4$.

Writing the gauge-fixed field again as $\bm\phi_1$, we obtain
\begin{align}
\label{eq:ml-hamiltonian}
H &=   \frac{1}{4}\bigg[\frac{A_1}{2\pi} \bigg]^2+ \sum_{j = 1}^{\infty} \bigg[ \bm{p}_j^2 + \frac{1}{4} \Big( \tilde{\bm{p}}_{j+\frac12} - \frac{\bm{\phi}_{j+1} - \bm{\phi}_j}{2\pi}\Big)^2 \bigg] \notag \\
&=   \frac{1}{64\pi^2 }(- \phi_1^1 + \phi_1^2 +\phi_1^3+ \phi_1^4 )^2+ \sum_{j = 1}^{\infty} \bigg[ \bm{p}_j^2 + \frac{1}{4} \Big( \tilde{\bm{p}}_{j+\frac12} - \frac{\bm{\phi}_{j+1} - \bm{\phi}_j}{2\pi}\Big)^2 \bigg],
\end{align}
with the constraints 
\begin{align}
\label{eq:ml-gauss}
&\hat{G}_1^a = G_1^1 G_1^a = 1 \quad  \text{and }\quad \tilde{\Gamma}_1 = 1, \notag \\
&G_{j+1}^I = 1 \quad  \text{and }\quad G_{j+\frac12}^I = 1 \qquad \text{for} \quad j \ge 1.
\end{align}

The boundary term of the chiral fermion parity should also be modified to keep the current gauge.
We further have to apply the gauge transformation 
\begin{align}
(-1)^{F_L}  \to (G_1^1 )^{-1} C_1 \prod_{j\ge 1}V_j = [(G_1^1 )^{-1} C_1 V_1]\prod_{j\ge 2}V_j,
\end{align}
Noticing that we can decompose
\begin{align}
V_1 &= e^{- \frac{i\pi}{4}(\tilde{\Gamma}_1 -1)}V_1^{\text{red}} e^{i \frac{\bm{e}\cdot \tilde{\bm{\phi}}_{\frac12}}{2}}, \notag \\
V_1 ^{\text{red}} &\equiv -i \psi_1^1 \psi_2^1e^{- \frac{i\pi}{4}(1-\tilde{\Gamma}_2)}\exp \Big[- i\pi \sum_{I=1}^4 \Big(p_1^I + \frac{\tilde{\phi}_{\frac32}^I}{2\pi} - \frac{\tilde{p}_{\frac32}^I}{2} \Big) \Big].
\end{align}
The factor at $j=1$ is 
\begin{align}
(G_1^1 )^{-1} C_1 V_1 =  - e^{\frac{i\pi }{4}} e^{-2\pi i p_1^1-i\tilde{\phi}_{\frac32}^1 } V_1  ^{\text{red}} e^{i \pi \bm{e} \cdot \tilde{\bm{p}}_{\frac12}}.
\end{align}
Then plugging the gauge fixing condition $\tilde{p}_{\frac12}^{\bm{e}} = \bm{e}\cdot \tilde{\bm{p}}_{\frac12} = 0$ and $\tilde{\Gamma}_1 = 1$, the chiral fermion parity is 
\begin{align}
(-1)^{F_L} &=   V_{ML} \prod_{j\ge 2} V_j, \quad V_{ML} =- e^{\frac{i\pi }{4}} e^{-2\pi i p_1^1-i\tilde{\phi}_{\frac32}^1 } V_1 ^{\text{red}}, \notag \\
V_1 ^{\text{red}} &=-i \psi_1^1 \psi_2^1e^{- \frac{i\pi}{4}(1-\tilde{\Gamma}_2)}\exp \Big[- i\pi \sum_{I=1}^4 \Big(p_1^I + \frac{\tilde{\phi}_{\frac32}^I}{2\pi} - \frac{\tilde{p}_{\frac32}^I}{2} \Big) \Big].
\end{align}
This is a symmetry of the Hamiltonian after the gauge fixing that also commutes with the remaining Gauss law constraints.

\section{Maldacena--Ludwig boundary condition}
\label{sec:MLbdy}

In this section, we verify that the boundary condition \eqref{eq:ml-hamiltonian}, \eqref{eq:ml-gauss} reproduces the Maldacena--Ludwig (ML) boundary condition\cite{Maldacena:1995pq,Affleck:1993np} in the continuum limit. We identify the infrared boundary condition by solving the spectrum of an open chain of sites $j=1,2,\dots,N$ with the Hamiltonian
\begin{equation}
    \begin{aligned}
    H&=\bm{p}_1^2+\frac{1}{4}\bm w_{\frac32}^2+\cdots+\frac{1}{4}\bm w_{N-\frac12}^2+\bm{p}_N^2\\
    &\quad+\frac{1}{64\pi^2}(-\phi^1_1+\phi^2_1+\phi^3_1+\phi^4_1)^2+\frac{1}{64\pi^2}(-\phi^1_N+\phi^2_N+\phi^3_N+\phi^4_N)^2
    \end{aligned}
\end{equation}
and the constraints
\begin{equation}
    \begin{gathered}
        \hat{G}_1^a=G^1_1G^a_1=1,\quad\hat{G}_N^a=G^1_NG^a_N=1,\quad\text{for}\quad a=2,3,4,\\
        \tilde{\Gamma}_1=\tilde\psi^1_1\tilde\psi^2_1\tilde\psi^3_1\tilde\psi^4_1=1,\quad\Gamma_N=\psi^1_N\psi^2_N\psi^3_N\psi^4_N=1,\\
        G_j^I=1,\quad\text{for}\quad j=2,3,\dots,N-1,\\
        G_{j+\frac12}^I=1,\quad\text{for}\quad j=1,2,\dots,N-1.
    \end{gathered}
\end{equation}
At the right end, the four-Majorana constraint should be $\Gamma_N=\psi^1_N\psi^2_N\psi^3_N\psi^4_N=1$, built from $\psi_N$ rather than $\tilde\psi_N$, so that it commutes with the link Gauss law $G^I_{N-\frac12}=\exp(i\pi\tilde{p}_{N-\frac12}^I)i\psi_{N-1}^I\tilde\psi^I_N$.

We first determine the allowed zero modes from the Gauss law constraints and then diagonalize the Hamiltonian. After repeating the analysis with a free boundary condition at one end, we take the continuum limit and compare the partition functions with the boundary-state amplitudes.

\subsection{Zero-mode quantization}
We use the Fock basis $\ket{n}$ of Appendix~\ref{appendix:fock_basis}. As in Section \ref{sec:gauging-zero-mode}, we denote the Hilbert space obtained by imposing the link Gauss law by $\mathcal{H}_\text{link}$. Since $G^I_{j+\frac12}$ acts on $\ket{n}$ as multiplication by $n_{j+\frac12}^I\exp(i\pi\tilde{p}^I_{j+\frac12})$, $\tilde{p}^I_{j+\frac12}$ is related to $n^I_{j+\frac12}$ as
\begin{equation}
    \tilde{p}^I_{j+\frac12}\in\begin{cases}
        2\mathbb{Z},& n_{j+\frac12}^I=+1\\
        2\mathbb{Z}+1,& n_{j+\frac12}^I=-1
    \end{cases}.
\end{equation}
We can label the states in $\mathcal{H}_\text{link}$ by $(\bm p_j,\tilde{\bm p}_{j+\frac12},\bm n_{\frac12})$, where $n_{\frac12}^I$ is an eigenvalue of $i\psi_N^I\tilde\psi_1^I$.

The site Gauss laws act on the label $(\bm p_j,\tilde{\bm p}_{j+\frac12},\bm n_{\frac12})$ as
\begin{equation}
    \begin{aligned}
        G_j^I&:\tilde{p}^I_{j\pm\frac12}\mapsto\tilde{p}^I_{j\pm\frac12}\pm1,\\
        \hat{G}_1^a&:\tilde{p}^{1,a}_{\frac32}\mapsto\tilde{p}^{1,a}_{\frac32}+1,\quad n^{1,a}_{\frac12}\mapsto-n^{1,a}_{\frac12},\\
        \hat{G}_N^a&:\tilde{p}^{1,a}_{N-\frac12}\mapsto\tilde{p}^{1,a}_{N-\frac12}-1,\quad n^{1,a}_{\frac12}\mapsto-n^{1,a}_{\frac12},\\
        \tilde{\Gamma}_1&:n^I_{\frac12}\mapsto-n^I_{\frac12},\\
        \Gamma_N&:n^I_{\frac12}\mapsto-n^I_{\frac12},
    \end{aligned}
\end{equation}
which preserve
\begin{align}
    2Q_D=-Q_w^1+Q_w^2+Q_w^3+Q_w^4,\quad\zeta^a=(-1)^{Q_w^1+Q_w^a}n^1_\frac{1}{2}n^a_\frac{1}{2},
\end{align}
where $Q_w^I=\sum_{j=1}^{N-1}\tilde{p}^I_{j+\frac12}$. These four quantities $Q_D,\zeta^2,\zeta^3,\zeta^4$ and $p_j^I$ determine the gauge orbit in $\mathcal{H}_\text{link}$.

Note that the fermion parity in the flavor $I$ is
\begin{equation}
    (-1)^{F^I}=\prod_{j=1}^Ni\tilde\psi_j^I\psi^I_j=-\prod_{j=1}^Ni\psi^I_j\tilde\psi^I_{j+1}=-n^I_{\frac12}\prod_{j=1}^{N-1}n^I_{j+\frac12}.
\end{equation}
Since $n^I_{j+\frac12}=(-1)^{\tilde{p}^I_{j+\frac12}}$ by the link Gauss law, we have
\begin{equation}
    (-1)^{F^I}=-n^I_{\frac12}(-1)^{Q_w^I},
\end{equation}
and
\begin{equation}
    \label{eq:zeta-parity}
    \zeta^a=(-1)^{F^1+F^a}
\end{equation}
in $\mathcal{H}_\text{link}$.

The following products generate the stabilizer of each gauge-orbit representative:
\begin{equation}
    S^a=\hat{G}_1^a\left(\prod_{j=2}^{N-1}G_j^1G_j^a\right)\hat{G}_N^a,\quad\tilde{\Gamma}_1\Gamma_N,
\end{equation}
and their action on a state is given by
\begin{align}
    \label{eq:stable-gauss-s}
    S^a\ket{\bm p_j,\tilde{\bm p}_{j+\frac12},\bm n_{\frac12}}&=
    \zeta^a e^{2\pi i(Q_m^1+Q_m^a)}\ket{\bm p_j,\tilde{\bm p}_{j+\frac12},\bm n_{\frac12}},\\
    \tilde{\Gamma}_1\Gamma_N\ket{\bm p_j,\tilde{\bm p}_{j+\frac12},\bm n_{\frac12}}&=
    (-1)^{2Q_D}\zeta^2\zeta^3\zeta^4\ket{\bm p_j,\tilde{\bm p}_{j+\frac12},\bm n_{\frac12}}.
\end{align}
Therefore, the zero-mode quantization is
\begin{equation}
   \zeta^a=e^{2\pi i(Q_m^1+Q_m^a)},\quad\zeta^2\zeta^3\zeta^4=(-1)^{2Q_D}.
\end{equation}
Since $\zeta^a=\pm1$, each $Q_m^1+Q_m^a\ (a=2,3,4)$ is either an integer or a half-integer. An even (odd) number of them are half-integers if $2Q_D$ is even (odd). Hence,
\begin{equation}
    \begin{aligned}
        Q_N^2&=-(Q_m^1+Q_m^2)+(Q_m^1+Q_m^3)+(Q_m^1+Q_m^4),\\
        Q_N^3&=-(Q_m^1+Q_m^3)+(Q_m^1+Q_m^4)+(Q_m^1+Q_m^2),\\
        Q_N^4&=-(Q_m^1+Q_m^4)+(Q_m^1+Q_m^2)+(Q_m^1+Q_m^3)
    \end{aligned}
\end{equation}
are all integers if $2Q_D$ is even and all half-integers if $2Q_D$ is odd. The summary of the zero-mode quantization is
\begin{equation}
    (Q_D,Q_N^2,Q_N^3,Q_N^4)\in\mathbb{Z}^4\cup\left(\mathbb{Z}+\frac{1}{2}\right)^4.
\end{equation}

Since $\zeta^a$ is a product of the fermion parities of flavors $1$ and $a$ as in \eqref{eq:zeta-parity}, $\zeta^2\zeta^3\zeta^4$ is the total fermion parity $(-1)^F$. Thus, the integer zero modes are $(-1)^F$ even and the half-integer zero modes are $(-1)^F$ odd.

\subsection{Spectrum}
We next diagonalize the Hamiltonian. We rotate to an orthonormal flavor basis:
\begin{equation}
    \label{eq:flavor-rotation}
    \begin{pmatrix}
        \hat\phi^D_j \\ \hat\phi^{2}_j \\ \hat\phi^{3}_j \\ \hat\phi^{4}_j
    \end{pmatrix}
    =\frac{1}{2}
    \begin{pmatrix}
        -1 & 1 & 1 & 1\\
        1 & -1 & 1 & 1\\
        1 & 1 & -1 & 1\\
        1 & 1 & 1 & -1
    \end{pmatrix}
    \begin{pmatrix}
        \phi^1_j \\ \phi^2_j \\ \phi^3_j \\ \phi^4_j
    \end{pmatrix}.
\end{equation}
We define $\hat{p}^\alpha_j,\hat w^\alpha_{j+\frac12}$ similarly. We assign the following quantities to the links outside the chain:
\begin{equation}
    \hat w_\frac12^D=-\frac{1}{2\pi}\hat\phi_1^D,\quad \hat w^D_{N+\frac12}=\frac{1}{2\pi}\hat\phi_N^D.
\end{equation}
Then, the commutation relations are
\begin{equation}
    [\hat{p}^\alpha_j,\hat{p}^\beta_l]=[\hat w^\alpha_{j+\frac12},\hat w^\beta_{l+\frac12}]=0,\quad[\hat{p}^\alpha_j,\hat w^\beta_{l+\frac12}]=\frac{i}{2\pi}\delta^{\alpha\beta}(\delta_{j,l+1}-\delta_{j,l}),\quad\text{for}\ \alpha,\beta=D,2,3,4,
\end{equation}
which have exactly the same form as in \eqref{eq:mw-commutation-relation}. Note that the coefficient $1/64\pi^2$ of the boundary term, derived in the previous section, is precisely such that the Hamiltonian and the commutation relations on the boundaries have the same form as in the bulk.

The three directions $a=2,3,4$ obey the Neumann boundary conditions, and the $D$ direction obeys the Dirichlet boundary condition. The corresponding spectra are derived in Appendix \ref{appendix:nn-bc} and \ref{appendix:dd-bc}. The frequencies and the coefficients of the zero modes are different in the Dirichlet and Neumann directions:
\begin{equation}
    H_\text{zero}=\frac{Q_D^2}{4(N+1)}+\frac{(Q_N^2)^2+(Q_N^3)^2+(Q_N^4)^2}{4N}.
\end{equation}
This is because the boundary terms were added at both ends. If we remove $\hat w^D_{N+\frac12}$ and $\hat{p}^D_N$ at the right end, all the chains have the same length. The coordinate $\hat\phi^D_N$ is then conserved, and we restrict to the sector $\hat\phi^D_N=0$. Then the Hamiltonian becomes
\begin{equation}
    \label{eq:exact-nn-hamiltonian}
    H=\frac{Q_D^2+(Q_N^2)^2+(Q_N^3)^2+(Q_N^4)^2}{4N}
    +\sum_{\alpha=D,2,3,4}\sum_{k=1}^{N-1}\omega^N_k\left(a^{\alpha\dagger}_ka^\alpha_k+\frac{1}{2}\right),
\end{equation}
whose spectrum is exactly triality invariant at finite $N$. This modification does not change the continuum limit, since the difference in the effective lengths is only one lattice spacing.

The three sectors
\begin{align}
    c&:(Q_D,Q_N^2,Q_N^3,Q_N^4)\in\mathbb{Z}^4,& &Q_D+\sum_{a=2,3,4}Q_N^a\in2\mathbb{Z}+1,\\
    v&:(Q_D,Q_N^2,Q_N^3,Q_N^4)\in\left(\mathbb{Z}+\frac{1}{2}\right)^4,&&Q_D+\sum_{a=2,3,4} Q_N^a\in2\mathbb{Z},\\
    s&:(Q_D,Q_N^2,Q_N^3,Q_N^4)\in\left(\mathbb{Z}+\frac{1}{2}\right)^4,&&Q_D+\sum_{a=2,3,4} Q_N^a\in2\mathbb{Z}+1,
\end{align}
have the same spectrum. Here, we label the sectors with respect to the original bosons rather than the rotated bosons in \eqref{eq:flavor-rotation}. The $s$ and $v$ sectors are $(-1)^F$ odd and the $c$ sector and the vacuum sector
\begin{equation}
    0:(Q_D,Q_N^2,Q_N^3,Q_N^4)\in\mathbb{Z}^4,\quad Q_D+\sum_{a=2,3,4}Q_N^a\in2\mathbb{Z}
\end{equation}
are $(-1)^F$ even.

We can calculate the partition function of the Hamiltonian~\eqref{eq:exact-nn-hamiltonian}:
\begin{equation}
    \label{eq:pat-func-mlml}
    Z_\text{ML,ML}(\beta,N)=\frac{\vartheta_3(\frac{i\beta}{4\pi N})^4+\vartheta_2(\frac{i\beta}{4\pi N})^4}{\prod_{k=1}^{N-1}\left(2\sinh\beta\omega_k^N/2\right)^4},
\end{equation}
where
\begin{equation}
    \vartheta_3(\tau)=\sum_{m\in\mathbb{Z}}q^{m^2/2},\quad\vartheta_2(\tau)=\sum_{m\in\mathbb{Z}}q^{(m+\frac12)^2/2},\quad q=e^{2\pi i\tau}
\end{equation}
are the Jacobi theta functions.

\subsection{Maldacena--Ludwig and free boundary conditions}
As an additional consistency check, we consider an open chain with the Maldacena--Ludwig boundary condition at the left end and the free boundary condition at the right end. The Hamiltonian is
\begin{equation}
    H=\bm{p}_1^2+\frac{1}{4}\bm w_{\frac32}^2+\cdots+\frac{1}{4}\bm w_{N-\frac12}^2+\bm{p}_N^2+\frac{1}{64\pi^2}(-\phi^1_1+\phi^2_1+\phi^3_1+\phi^4_1)^2
\end{equation}
and the constraints are
\begin{equation}
    \begin{gathered}
        \hat{G}_1^a=G^1_1G^a_1=1,\quad\text{for}\quad a=2,3,4,\\
        \tilde{\Gamma}_1=\tilde\psi^1_1\tilde\psi^2_1\tilde\psi^3_1\tilde\psi^4_1=1,\\
        G_j^I=1,\quad\text{for}\quad j=2,3,\dots,N,\\
        G_{j+\frac12}^I=1,\quad\text{for}\quad j=1,2,\dots,N-1.
    \end{gathered}
\end{equation}

In this case, the site Gauss laws preserve $\zeta^a$ but not $Q_D$. The independent combinations of the Gauss laws which preserve the label $(p^I_j,\tilde{p}^I_{j+\frac12},n^I_\frac12)$ are
\begin{equation}
    S^a=\hat{G}_1^a\left(\prod_{j=2}^{N-1}G^1_jG^a_j\right)G^1_NG^a_N,
\end{equation}
which act on the states in $\mathcal{H}_\text{link}$ as in \eqref{eq:stable-gauss-s}. Thus, the zero-mode quantization is
\begin{equation}
    \zeta^a=e^{2\pi i(Q_m^1+Q_m^a)},
\end{equation}
so the zero modes of the three Neumann-Neumann directions are integers or half-integers:
\begin{equation}
    (Q_N^2,Q_N^3,Q_N^4)\in\mathbb{Z}^3\cup\left(\mathbb{Z}+\frac{1}{2}\right)^3.
\end{equation}
As in the previous case, $(-1)^F=\zeta^2\zeta^3\zeta^4=(-1)^{2(Q_N^2+Q_N^3+Q_N^4)}$ so the integer zero modes are $(-1)^F$ even and the half-integer zero modes are $(-1)^F$ odd.

The three Neumann-Neumann directions have the same spectrum as before. The spectrum of the Dirichlet-Neumann direction is given in Appendix \ref{appendix:dn-bc}. The total Hamiltonian is
\begin{equation}
    H=\frac{(Q_N^2)^2+(Q_N^3)^2+(Q_N^4)^2}{4N}+\sum_{k=1}^N\omega^{DN}_k\left(a^{D\dagger}_ka^D_k+\frac12\right)+\sum_{a=2,3,4}\sum_{k=1}^{N-1}\omega^N_k\left(a^{a\dagger}_ka^a_k+\frac12\right).
\end{equation}
The partition function is
\begin{equation}
    \label{eq:pat-func-mlfree}
    Z_\text{ML,free}(\beta,N)=\frac{\vartheta_3(\frac{i\beta}{4\pi N})^3+\vartheta_2(\frac{i\beta}{4\pi N})^3}{\prod_{k=1}^N\left(2\sinh\beta\omega_k^{DN}/2\right)\prod_{k=1}^{N-1}\left(2\sinh\beta\omega_k^N/2\right)^3}.
\end{equation}

\subsection{Continuum limit}
To take the continuum limit, we restore the lattice spacing $a$ and rescale the Hamiltonian as $\frac{2\pi}{a}H$ so that the propagation velocity in the continuum is normalized to unity. We then take $a\to0$ and $N\to\infty$, keeping the physical length $L=Na$ fixed. The vacuum energy of the Hamiltonian~\eqref{eq:exact-nn-hamiltonian} is
\begin{equation}
    \begin{aligned}
        4\sum_{k=1}^{N-1}\frac{1}{a}\sin\frac{\pi k}{2N}
        &=\frac{2}{a}\left(\cot\frac{\pi}{4N}-1\right)\\
        &=\frac{8L}{\pi a^2}-\frac{2}{a}-\frac{\pi}{6L}+O(a^2).
    \end{aligned}
\end{equation}
After subtracting the non-universal bulk and boundary energies, the remaining term $-\frac{\pi c}{24L}$ with $c=4$ agrees with the universal Casimir energy of an open chain, and the continuum limit of the Hamiltonian is
\begin{equation}
    \begin{aligned}
        H_\text{ML,ML}&=\lim_{a\to0}\left[\frac{2\pi}{a}H-\left(\frac{8L}{\pi a^2}-\frac{2}{a}\right)\right]\\
        &=\frac{\pi}{L}\left(\frac{Q_D^2+(Q_N^2)^2+(Q_N^3)^2+(Q_N^4)^2}{2}+\sum_{\alpha=D,2,3,4}\sum_{k=1}^\infty kn_k^\alpha-\frac{1}{6}\right)
    \end{aligned}
\end{equation}
and the partition function is
\begin{equation}
    Z_\text{ML,ML}(\tau)=\frac{\vartheta_3(\tau)^4+\vartheta_2(\tau)^4}{\eta(\tau)^4},
\end{equation}
where $\tau=\frac{i\beta}{2L},q=e^{2\pi i\tau}=e^{-\pi\beta/L}$ and
\begin{equation}
    \eta(\tau)=q^{1/24}\prod_{k=1}^\infty(1-q^k).
\end{equation}
When we insert $(-1)^F$, the signs of the $v$ and $s$ sectors flip and the partition function becomes
\begin{equation}
    Z_\text{ML,ML}^{(-1)^F}(\tau)=\frac{\vartheta_3(\tau)^4-\vartheta_2(\tau)^4}{\eta(\tau)^4}.
\end{equation}

For the ML-free boundary condition, the vacuum energy of the Dirichlet-Neumann direction is
\begin{equation}
    \begin{aligned}
        \frac{1}{a}\sum_{k=1}^N\sin\frac{(2k-1)\pi}{4N+2}
        &=\frac{1}{2a}\left(\csc\frac{\pi}{4(N+1/2)}-1\right)\\
        &=\frac{2L}{\pi a^2}+\left(\frac1\pi-\frac12\right)\frac{1}{a}+\frac{\pi}{48L}+O(a).
    \end{aligned}
\end{equation}
After subtracting the non-universal bulk and boundary energies, the continuum limit of the Hamiltonian is
\begin{equation}
    \begin{aligned}
        H_\text{ML,free}&=\lim_{a\to0}\left[\frac{2\pi}{a}H-\left(\frac{8L}{\pi a^2}+\left(\frac1\pi-2\right)\frac{1}{a}\right)\right]\\
        &=\frac{\pi}{L}\left(\frac{(Q_N^2)^2+(Q_N^3)^2+(Q_N^4)^2}{2}+\sum_{k=1}^\infty \left(k-\frac12\right)n_k^D+\sum_{a=2,3,4}\sum_{k=1}^\infty kn_k^a-\frac{5}{48}\right)
    \end{aligned}
\end{equation}
and the partition function is
\begin{equation}
    Z_\text{ML,free}(\tau)=\frac{\vartheta_3(\tau)^3+\vartheta_2(\tau)^3}{\eta(\tau)^3}\sqrt\frac{\eta(\tau)}{\vartheta_4(\tau)},
\end{equation}
where
\begin{equation}
    \vartheta_4(\tau)=\sum_{m\in\mathbb{Z}}(-1)^mq^{m^2/2}=\prod_{k=1}^\infty(1-q^k)(1-q^{k-1/2})^2.
\end{equation}
The $(-1)^F$-inserted partition function is
\begin{equation}
    Z_\text{ML,free}^{(-1)^F}(\tau)=\frac{\vartheta_3(\tau)^3-\vartheta_2(\tau)^3}{\eta(\tau)^3}\sqrt\frac{\eta(\tau)}{\vartheta_4(\tau)}.
\end{equation}

\subsection{Comparison with the continuum theory}
Let us compare the partition functions with those in the continuum theory. Maldacena and Ludwig first studied the partition functions involving the Maldacena--Ludwig boundary condition\cite{Maldacena:1995pq}. Here we use the modular $S$ transformation and compare the boundary-state amplitudes\cite{Cardy:1989ir}. The Maldacena--Ludwig boundary states are\cite{Fukusumi:2021zme}
\begin{equation}
    \ket{\text{ML}}_\text{NS}=\sqrt2\kket{0}_\omega,\quad
    \ket{\text{ML}}_\text{R}=\sqrt2\kket{c}_\omega.
\end{equation}
Here, $\kket{0}_\omega$ and $\kket{c}_\omega$ denote the $\omega$-twisted Ishibashi states\cite{Ishikawa:2005ea} associated with the vacuum and cospinor representations of $\mathfrak{so}(8)_1$, respectively, where $\omega$ is the order-2 triality automorphism exchanging the vector and spinor representations and fixing the vacuum and cospinor representations. The ML-ML amplitudes are
\begin{align}
    {}_\text{NS}\bra{\text{ML}}e^{-LH_\text{closed}}\ket{\text{ML}}_\text{NS}&=2\chi_0(\tilde\tau)=\frac{\vartheta_3(\tilde\tau)^4+\vartheta_4(\tilde\tau)^4}{\eta(\tilde\tau)^4},\\
    {}_\text{R}\bra{\text{ML}}e^{-LH_\text{closed}}\ket{\text{ML}}_\text{R}&=2\chi_c(\tilde\tau)=\frac{\vartheta_3(\tilde\tau)^4-\vartheta_4(\tilde\tau)^4}{\eta(\tilde\tau)^4},
\end{align}
where $\chi_0$ and $\chi_c$ are the characters of the vacuum and cospinor representations of $\mathfrak{so}(8)_1$ and $\tilde\tau=-1/\tau$. Performing the modular $S$ transformation, these amplitudes agree with the continuum limits of our lattice partition functions. The normalization $g=\sqrt2$ is the boundary entropy\cite{Affleck:1991tk} of the Maldacena--Ludwig boundary state\cite{Smith:2019jnh,Smith:2020rru}.

For the Maldacena--Ludwig and free boundary conditions, the free boundary states are\cite{Fukusumi:2021zme}
\begin{equation}
    \ket{B_\pm}_\text{NS}=\kket{0}\pm\kket{v},\quad\ket{B_\pm}_\text{R}=\kket{s}\pm\kket{c},
\end{equation}
where $\kket{0},\kket{v},\kket{s},\kket{c}$ are the ordinary Ishibashi states of the representations of $\mathfrak{so}(8)_1$. The amplitude in the NS sector is evaluated in \cite{Numasawa:2026vja} using the conformal embedding $\mathfrak{so}(8)_1\supset\mathfrak{so}(7)_1\times\mathrm{Ising}$, and the amplitude in the R sector can be obtained in the same way:
\begin{align}
    {}_\text{NS}\bra{\text{ML}}e^{-LH_\text{closed}}\ket{B_\pm}_\text{NS}&=\sqrt2(\chi_0^{\mathfrak{so}(7)_1}(\tilde\tau)\chi_I^\text{Ising}(\tilde\tau)-\chi_{\bm7}^{\mathfrak{so}(7)_1}(\tilde\tau)\chi_\epsilon^\text{Ising}(\tilde\tau)),\\
    {}_\text{R}\bra{\text{ML}}e^{-LH_\text{closed}}\ket{B_\pm}_\text{R}&=\pm\sqrt2(\chi_{\bm7}^{\mathfrak{so}(7)_1}(\tilde\tau)\chi_I^\text{Ising}(\tilde\tau)-\chi_0^{\mathfrak{so}(7)_1}(\tilde\tau)\chi_\epsilon^\text{Ising}(\tilde\tau)).
\end{align}
Expressing the characters in terms of the Jacobi theta functions and the Dedekind eta function, we obtain
\begin{align}
    {}_\text{NS}\bra{\text{ML}}e^{-LH_\text{closed}}\ket{B_\pm}_\text{NS}&=\frac{\vartheta_3(\tilde\tau)^3+\vartheta_4(\tilde\tau)^3}{\eta(\tilde\tau)^3}\sqrt\frac{\eta(\tilde\tau)}{\vartheta_2(\tilde\tau)},\\
    {}_\text{R}\bra{\text{ML}}e^{-LH_\text{closed}}\ket{B_\pm}_\text{R}&=\pm\frac{\vartheta_3(\tilde\tau)^3-\vartheta_4(\tilde\tau)^3}{\eta(\tilde\tau)^3}\sqrt\frac{\eta(\tilde\tau)}{\vartheta_2(\tilde\tau)}.
\end{align}
Performing the modular $S$ transformation, the amplitudes for $\ket{B_+}$ agree with the continuum limits of our lattice partition functions.

The agreement in both the NS and R sectors confirms that our lattice realization of the Maldacena--Ludwig boundary condition correctly reproduces the open-string spectrum and its grading by the fermion parity $(-1)^F$.

\section{Wavepacket propagation}
\label{sec:WavePacket}
In this section, we numerically demonstrate how the boundary conditions act on a fermion by simulating the scattering of a wavepacket off the boundary. Since the Hamiltonian is quadratic in the gauge-invariant variables, we can solve the Heisenberg equations exactly. We find that the free boundary condition simply reflects a left-moving fermion into a right-moving fermion, whereas the Maldacena--Ludwig boundary condition converts a fermion in one copy into an excitation with charge $\frac12$ in each copy, as expected from the continuum analysis\cite{Callan:1982au,Polchinski:1984uw,Affleck:1993np,Maldacena:1995pq,Tachikawa:2026cxd}. We also show that the excitation with charge $\frac12$ is a fermion attached to a $(-1)^{F_R}$ line ending on the boundary, in accordance with the description of the outgoing state as a twist operator attached to a topological line\cite{vanBeest:2023dbu,Wei:2026fsn,Ohmori:2026tip,Cordova:2026dtw}.

\subsection{Free boundary condition}
As a simple case, we first consider an open chain of sites $j=1,2,\dots,N$ with free boundary conditions:
\begin{equation}
    H=p_1^2+\frac{1}{4}w_{\frac{3}{2}}^2+\cdots+\frac{1}{4}w_{N-\frac{1}{2}}^2+p_N^2.
\end{equation}
Since the local Hilbert spaces are infinite dimensional, it is impractical to evolve a state vector directly. We therefore work in the Heisenberg picture. The Heisenberg equations for the gauge-invariant quantities in the Hamiltonian are given by
\begin{align}
    \frac{d}{dt}p_j(t)&=\frac{1}{4\pi}(w_{j-\frac{1}{2}}(t)-w_{j+\frac{1}{2}}(t)),\\
    \frac{d}{dt}w_{j+\frac{1}{2}}(t)&=\frac{1}{\pi}(p_j(t)-p_{j+1}(t))
\end{align}
with the convention $w_{\frac{1}{2}}(t)=w_{N+\frac{1}{2}}(t)=0$. The quadratic Hamiltonian gives a closed linear system for the gauge-invariant operators. We can solve it and write $p_j(t),w_{j+\frac{1}{2}}(t)$ as linear combinations of $p_j(0)=p_j,w_{j+\frac{1}{2}}(0)=w_{j+\frac{1}{2}}$.

We are interested in the densities of $H,Q_L,Q_R$:
\begin{equation}
    \label{eq:densities}
    h_j=p_j^2+\frac{w_{j-\frac{1}{2}}^2+w_{j+\frac{1}{2}}^2}{8},\quad
    \rho_{L,j}=p_j-\frac{w_{j-\frac{1}{2}}+w_{j+\frac{1}{2}}}{4},\quad
    \rho_{R,j}=p_j+\frac{w_{j-\frac{1}{2}}+w_{j+\frac{1}{2}}}{4}.
\end{equation}
In this section, we use these symmetrized densities. Since $h_j$ is quadratic and $\rho_L,\rho_R$ are linear, it is sufficient to compute the one- and two-point functions of $p_j$ and $w_{j+\frac{1}{2}}$.

We take the initial state to be a superposition of states with a single left-moving fermion:
\begin{equation}
    \label{eq:initial-state}
    \ket\psi=\sum_{j=1}^{N-1}\exp\left(-\frac{(j-j_0)^2}{4s^2}+ipj\right)\Psi_{L,j}\ket0,
\end{equation}
where we set $N=200,\ j_0=100,\ s=8,\ p=-0.2$ in the numerical calculation. Since the wavepacket has a momentum spread of order $\frac{1}{2s}=0.0625$, we choose $p<0$ with $\frac{1}{2s}<|p|\ll\pi$, so that the wavepacket lies in the momentum range where $\Psi_{L,j}$ creates the low-energy left-moving fermion. We defer the calculation of the expectation values in this state to Appendix~\ref{appendix:one-fermion}.

\begin{figure}[tb]
  \centering
  \includegraphics[width=13cm]{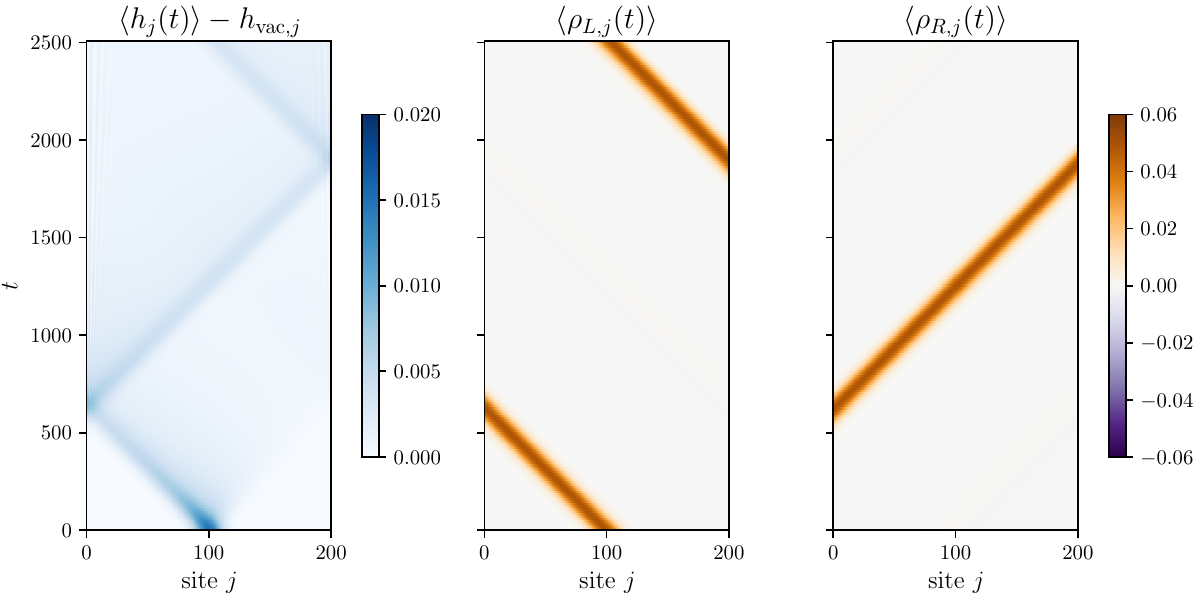}
  \caption{Time evolution of the one-fermion wavepacket~\eqref{eq:initial-state} with free boundary conditions ($N=200,j_0=100,s=8,p=-0.2$). Left: energy density measured from the vacuum. Middle and right: left- and right-moving charge densities, which share the color scale. The wavepacket moves with velocity $\frac{1}{2\pi}$, and $Q_L$ is converted into $Q_R$ and vice versa at each reflection.}
  \label{fig:free}
\end{figure}

The result of the calculation is shown in Figure~\ref{fig:free}. First, the wavepacket moves to the left with velocity $1/2\pi$. From the Heisenberg equations, $p_j$ obeys
\begin{equation}
    \frac{d^2}{dt^2}p_j(t)=\frac{1}{(2\pi)^2}(p_{j+1}(t)-2p_j(t)+p_{j-1}(t)),
\end{equation}
so long-wavelength excitations propagate with velocity $v=1/2\pi$. At each reflection, the left-moving charge $Q_L$ is converted into the right-moving charge $Q_R$ and vice versa. This behavior is consistent with the continuum.

While the charge density propagates without significant dispersion, the energy density exhibits dispersion. This difference arises because $\Psi_{L,j}$ is localized on site $j$ and link $j+\frac12$, and therefore contains the normal modes of the Hamiltonian at all lattice momenta $\kappa\in(-\pi,\pi]$, including the high-momentum modes with $|\kappa|\sim O(1)$. Since the charge density is a linear quantity, it is also linear in the creation and annihilation operators. The expectation values of the creation and annihilation operators with momentum $\kappa$ measure the overlap between two components of the wavepacket whose total momenta differ by $\kappa$. Thus, for the wavepacket whose total momentum has width $\frac{1}{2s}$, only modes with $|\kappa|\lesssim\frac{1}{s}$ contribute. These long-wavelength modes propagate with the common velocity $\frac{1}{2\pi}$, so the charge density keeps its shape. In contrast, since the energy density is a quadratic quantity, it is not subject to this restriction and is affected by high-momentum modes.

\subsection{Maldacena--Ludwig boundary condition}
For the Maldacena--Ludwig boundary condition, we add quadratic terms at both ends:
\begin{equation}
    H=\sum_{I=1}^4H_\text{free}^I+\frac{1}{64\pi^2}(-\phi_1^1+\phi_1^2+\phi_1^3+\phi_1^4)^2+\frac{1}{64\pi^2}(-\phi_N^1+\phi_N^2+\phi_N^3+\phi_N^4)^2.
\end{equation}
Similarly, we add the quadratic terms to the energy density at both boundaries $h_1,h_N$.

\begin{figure}[tb]
  \centering
  \includegraphics[width=13cm]{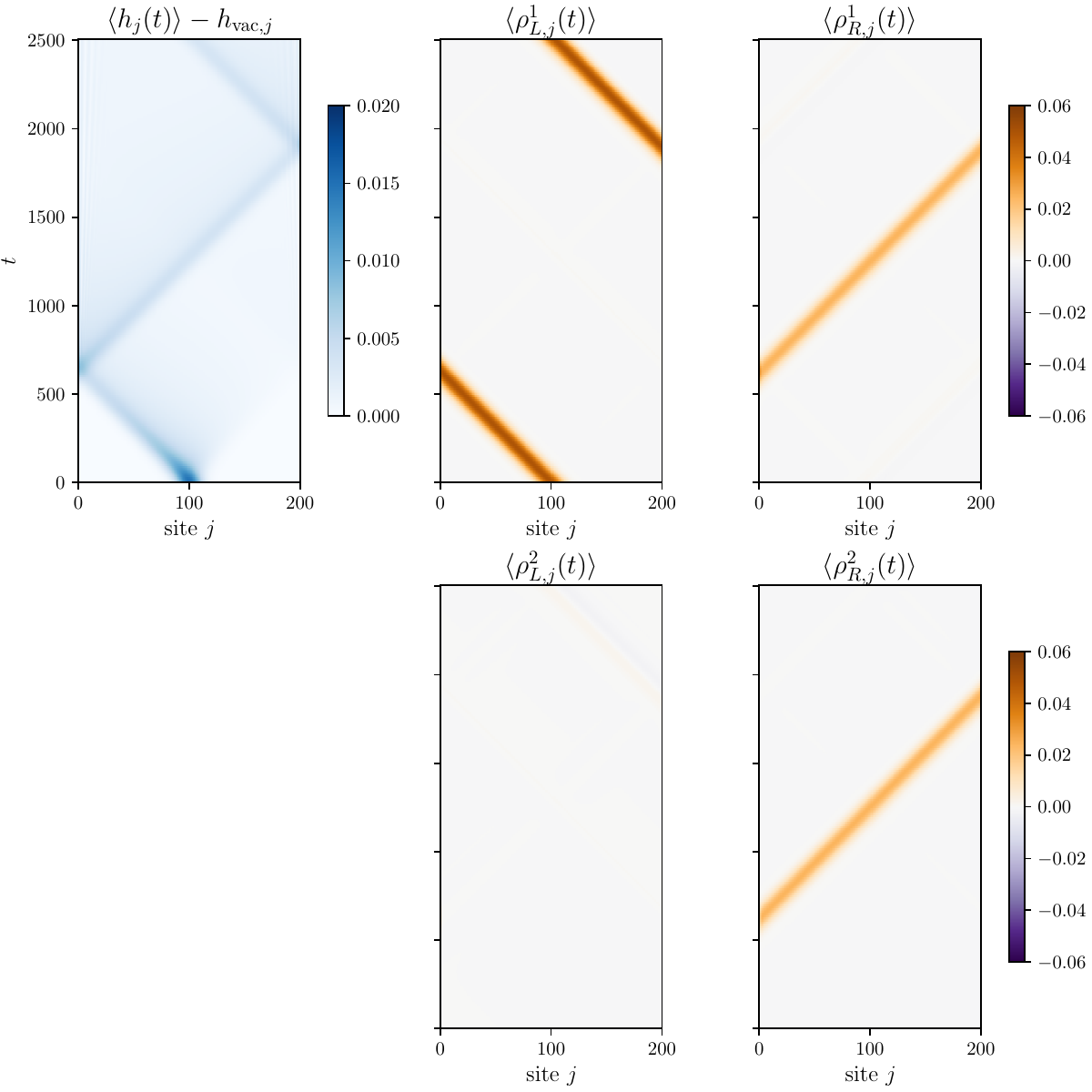}
  \caption{Same as Figure~\ref{fig:free} for the Maldacena--Ludwig boundary conditions. The energy density is summed over all copies. Top: copy $I=1$, where the initial wavepacket lies. Bottom: copy $I=2$ (copies 3 and 4 are identical).}
  \label{fig:ml}
\end{figure}

We use the same initial state, now prepared in the first copy $I=1$. Figure~\ref{fig:ml} shows the densities. Since copies $I=2,3,4$ are symmetric, they behave identically, and we only show $I=1,2$. The energy density behaves the same way as in the free case. However, the charges behave quite differently. After the first reflection, the right-moving charge is shared equally among the four copies.

\begin{figure}[tb]
  \centering
  \includegraphics[width=13cm]{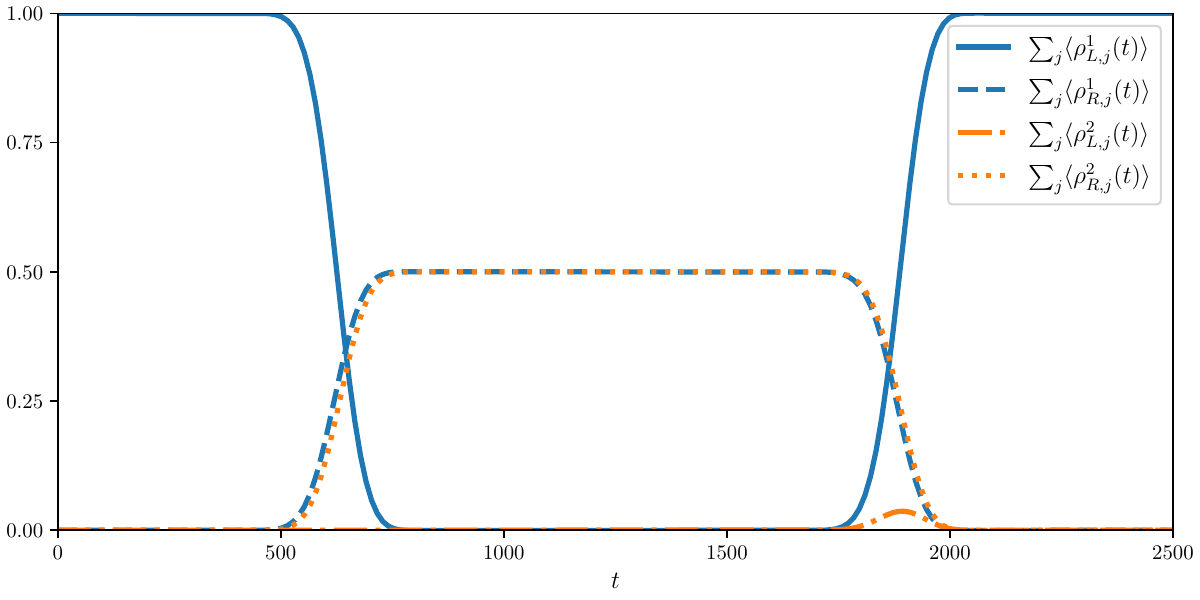}
  \caption{Total left- and right-moving charges in copies $I=1,2$. The charge $Q_L^1=1$ splits into $Q_R^I=1/2,\ I=1,2,3,4$ after the first reflection and is restored after the second.}
  \label{fig:ml-charges}
\end{figure}

Figure~\ref{fig:ml-charges} shows the total charges $Q^I_{L/R}=\sum_{j=1}^N\rho^I_{L/R,j}$. After the first reflection, $Q^I_R=\frac12$ for all $I$. This agrees with the Maldacena--Ludwig reflection matrix\cite{Maldacena:1995pq,Tachikawa:2026cxd}
\begin{equation}
    H=\frac{1}{2}\begin{pmatrix}
        1 & 1 & 1 & 1\\
        1 & 1 & -1 & -1\\
        1 & -1 & 1 & -1\\
        1 & -1 & -1 & 1
    \end{pmatrix},
\end{equation}
which maps $(1,0,0,0)$ to $(\frac{1}{2},\frac{1}{2},\frac{1}{2},\frac{1}{2})$. Thus a single fermion is converted into an excitation with charge $1/2$ in each copy, which is not a local fermion state. Since $H^2=1$, the second reflection at the right boundary restores $Q^1_L=1$.

Now we know that a left-moving fermion becomes a state with $\bm Q_R=(\frac12,\frac12,\frac12,\frac12)$ after reflection. There is a gauge-invariant fermion operator with $\bm Q_R=(\frac12,\frac12,\frac12,\frac12)$\footnote{To be precise, the charges of $\mathcal{R}_1$ are $\bm{Q}_L=(\frac14,\frac14,\frac14,\frac14)$ and $\bm{Q}_R=(\frac14,\frac14,\frac14,\frac14)$ in our convention.} similar in form to that of~\eqref{eq:spinor-fermions}:
\begin{align}
    \mathcal{R}_j&=\exp(-2\pi ip^1_1-i\tilde\phi^1_\frac{3}{2})V^R_1\cdots V^R_{j-1}iS_j\exp\left[\frac{i}{2}\sum_{I=1}^4\left(\frac{1}{2}\phi^I_j+\tilde\phi^I_{j-\frac12}\right)\right],\\
    \mathcal{R}_1&=\exp(-2\pi ip^1_1-i\tilde\phi^1_\frac{3}{2})iS_1\exp\left(\frac{i}{4}\sum_{I=1}^4\phi^I_1\right),
\end{align}
where $V^R_j$ is the local factor of $(-1)^{F_R}$:
\begin{equation}
    V_j^R=-iS_jS_{j+1}^{-1}\exp\left[-i\pi\sum_{I=1}^4\left(p^I_j+\frac{\tilde\phi^I_{j+\frac12}-\tilde\phi^I_{j-\frac12}}{2\pi}+\frac12\tilde{p}^I_{j+\frac12}\right)\right],
\end{equation}
with a convention $\tilde\phi^I_{\frac12}=0$ in $V_1^R$. We can interpret $\mathcal{R}_j$ as a spinor fermion at site $j$ attached to a $(-1)^{F_R}$ line that ends on the boundary\cite{vanBeest:2023dbu,Wei:2026fsn}. The charges $\bm Q_L,\bm Q_R$ are related to the zero modes $Q_D,Q_N^a$ by
\begin{align}
    Q_D&=\frac12\begin{pmatrix}
        -1&1&1&1
    \end{pmatrix}
    \begin{pmatrix}
        Q_R^1-Q_L^1\\
        Q_R^2-Q_L^2\\
        Q_R^3-Q_L^3\\
        Q_R^4-Q_L^4
    \end{pmatrix}
    +\frac{\hat\phi^D_N-\hat\phi^D_1}{2\pi},\\
    \begin{pmatrix}
        Q_N^2\\
        Q_N^3\\
        Q_N^4
    \end{pmatrix}
    &=\frac12\begin{pmatrix}
        1&-1&1&1\\
        1&1&-1&1\\
        1&1&1&-1
    \end{pmatrix}
    \begin{pmatrix}
        Q_R^1+Q_L^1\\
        Q_R^2+Q_L^2\\
        Q_R^3+Q_L^3\\
        Q_R^4+Q_L^4
    \end{pmatrix},
\end{align}
so the fermion $\Psi^1_{L,j}$ and $\mathcal{R}_j$ have the same charges $(Q_D,Q_N^2,Q_N^3,Q_N^4)=(\frac12,\frac12,\frac12,\frac12)$ and belong to the vector sector $v$.

\begin{figure}[tb]
  \centering
  \includegraphics[width=14cm]{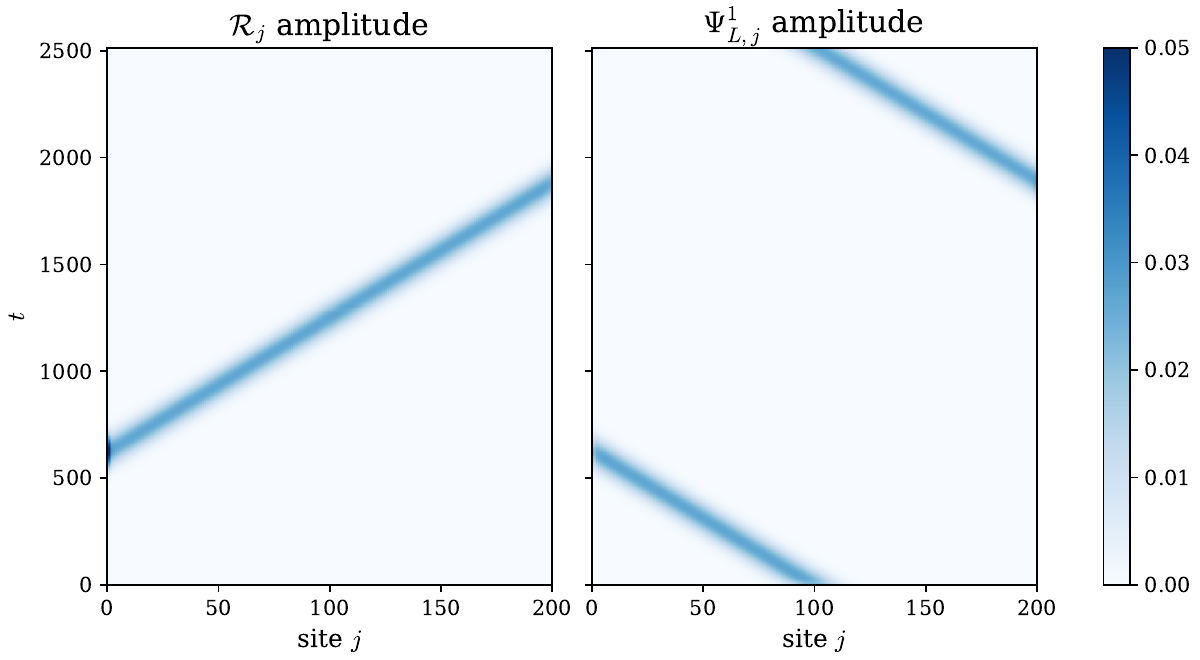}
  \caption{Squared normalized amplitudes $|A^{O}_j(t)|^2$ between the time-evolved wavepacket~\eqref{eq:initial-state} and the states $O_j\ket0$ with the Maldacena--Ludwig boundary condition at both ends ($N=200,j_0=100,s=8,p=-0.2$). Left: $O_j=\mathcal R_j$. Right: $O_j=\Psi^1_{L,j}$. The wavepacket overlaps with $\Psi^1_{L,j}\ket0$ before the first reflection and after the second, and only with $\mathcal R_j\ket0$ between the two reflections.}
  \label{fig:ml-spinor-amplitude}
\end{figure}

We calculate the normalized transition amplitudes
\begin{equation}
    A^O_j(t)=\frac{\bra0O_j^\dagger e^{-iHt}\ket\psi}{\|O_j\ket0\|\|\ket\psi\|},\qquad \text{where $O_j=\Psi^1_{L,j}$ or $\mathcal{R}_j$}.
\end{equation}
The calculation is explained in Appendix~\ref{appendix:amplitudes}. Figure~\ref{fig:ml-spinor-amplitude} shows that the wavepacket overlaps only with $\Psi^1_{L,j}\ket0$ before the first reflection and only with $\mathcal R_j\ket0$ after it, moving to the right with velocity $\frac{1}{2\pi}$. After the second reflection, it overlaps with $\Psi^1_{L,j}\ket0$ again.

\begin{figure}[tb]
  \centering
  \includegraphics[width=14cm]{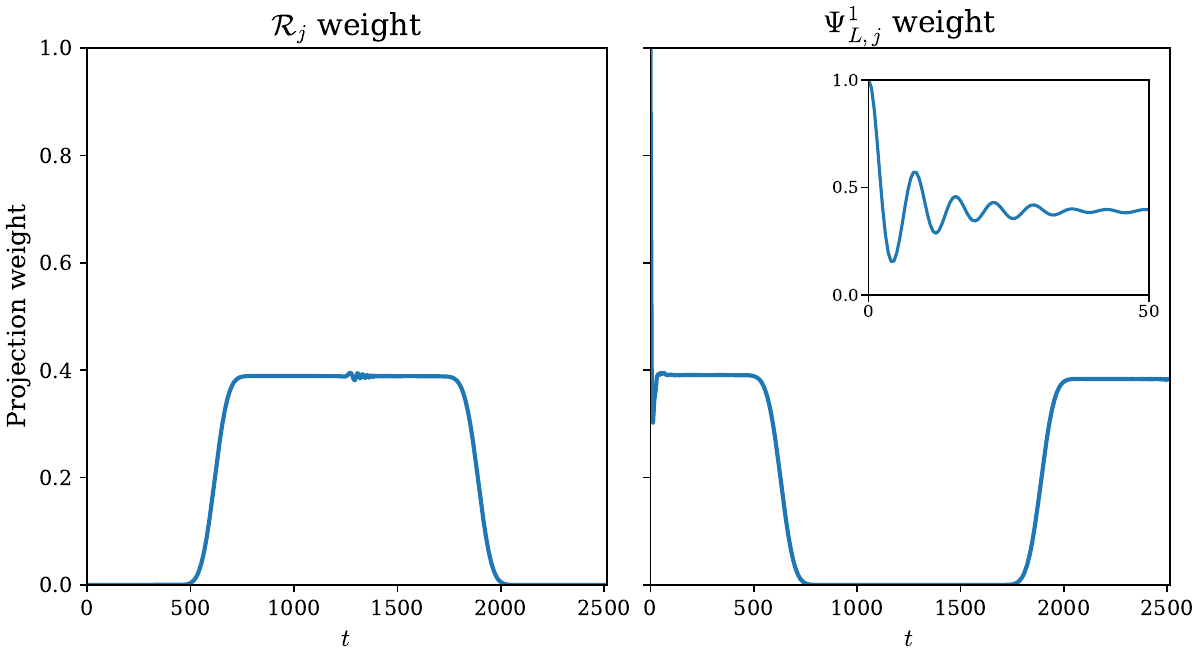}
  \caption{Weights $P_{\mathcal R}(t)$ (left) and $P_{\Psi^1_L}(t)$ (right) of the time-evolved wavepacket in the span of the states $\mathcal R_j\ket0$ and $\Psi^1_{L,j}\ket0$, respectively, for the same parameters as in Figure~\ref{fig:ml-spinor-amplitude}. Inset: $P_{\Psi^1_L}(t)$ for $0\le t\le50$, which drops from $1$ to about $0.39$. Between the two reflections, $P_{\Psi^1_L}$ vanishes and $P_{\mathcal R}\approx0.39$.}
  \label{fig:ml-spinor-weight}
\end{figure}

Since the states $O_j\ket0$ at different sites are not orthogonal, we also compute the weight of $e^{-iHt}\ket\psi$ in their span,
\begin{equation}
    P_{O}(t)=\frac{1}{\braket{\psi|\psi}}\sum_{j,k}\bra\psi e^{iHt}O_j\ket0\,(G^{O})^{-1}_{jk}\,\bra0O_k^\dagger e^{-iHt}\ket\psi,\quad
    G^{O}_{jk}=\bra0O_j^\dagger O_k\ket0 .
\end{equation}
 The result is shown in Figure~\ref{fig:ml-spinor-weight}. Within a short time, $P_{\Psi^1_L}$ drops from 1 to about $0.39$. After the first reflection, $P_{\Psi^1_L}$ vanishes and $P_{\mathcal R}$ reaches the same value, about $0.39$. Thus, the wavepacket is converted into the excitation created by $\mathcal R_j$, a spinor fermion attached to a $(-1)^{F_R}$ line ending on the boundary.

The initial drop of $P_{\Psi^1_L}$ is a lattice effect that is not related to the boundary, caused by high-momentum modes with $|\kappa|\sim O(1)$ in $\Psi_{L,j}^1$. Since high-momentum modes propagate at velocities different from that of low-momentum modes, their phases drift relative to the same modes in the reference states $\Psi^1_{L,k}\ket0$. Consequently, what remains is the overlap between the components containing only low-momentum left-moving modes, which become the left-moving fermion in the continuum limit. Since this component has the same fraction in the wavepacket and the reference states, the weight is the square of this fraction. The plateau value $0.39$ thus corresponds to the fraction $\sqrt{0.39}\approx0.62$.

\section{Conclusion}
\label{sec:conclusion}
In this paper, we have studied what happens microscopically when a fermion wavepacket scatters off the Maldacena--Ludwig wall.
Using four copies of the fermionic modified Villain model, we have constructed an exactly solvable lattice realization of the Maldacena--Ludwig boundary condition and studied the scattering process in real time.
We have shown that an incoming fermion in the vector representation is reflected as a spinor excitation in the twisted sector, attached to a chiral fermion parity line ending on the boundary.
A key ingredient in our construction is the microscopic realization of chiral triality as a non-invertible symmetry.

After reviewing the fermionic modified Villain model in Section~\ref{sec:review}, we gauge the chiral fermion parity symmetry in Section~\ref{sec:gauging}. The main step is to refine the local decomposition of $(-1)^{F_L} = e^{i\pi Q_L}$. Dressing the bosonic factors with fermion operators yields mutually commuting local generators that square to the identity. This construction makes it possible to gauge the symmetry and gives an explicit lattice realization of the cancellation of the ’t Hooft anomaly for eight Majorana fermions.

The spectrum of the gauged theory exhibits the expected exchange of the left-moving vector and spinor representations. The spinor representation appears in the Neveu--Schwarz sector, while the vector representation appears in the Ramond sector. We also trace this exchange at the level of operators. One flavor of the right-moving fermions requires a local dressing to make it gauge invariant under the refined generators. In the left-moving sector, the original vector fermion can appear at the endpoint of a Wilson line. We also construct a local gauge-invariant fermion operator carrying a spinor weight. Together, the spectrum and the operator construction show how gauging exchanges the vector and spinor representations in the left-moving sector.

In Section~\ref{sec:TrialityOp}, we construct the chiral triality operator within the original theory, which gives the triality transformation for left-moving sectors.
In the staggered boson viewpoint, this is the chiral charge conjugation in the special direction.
We construct the triality operator as the non-invertible one-site translation operator in the staggered boson description.
We apply the chiral triality operator to the fermion bilinear and confirm that they are mapped to the twist operator connected to the string of chiral fermion parity, and the operator transforms in the spinor representation.

In Section~\ref{sec:SMG}, we study symmetric mass generation in the fermionic Villain model.
We first construct a lattice version of the $ SO(8) $ Gross--Neveu interaction.
Following the observation of Fidkowski and Kitaev, we then obtain the Fidkowski--Kitaev interaction by applying the chiral triality transformation derived in Section~\ref{sec:TrialityOp}.
This construction determines the microscopic form of the interaction, including the Klein factor.
We also show that the ground state is unique in the strong-coupling limit.
Then, we construct the Maldacena--Ludwig boundary condition by applying the Fidkowski--Kitaev interaction on a half-line.
In this way, we find the correct boundary condition including the residual gauge constraint at the boundary.

In Section~\ref{sec:MLbdy}, we study the spectrum of the four-fermion Villain model involving the Maldacena--Ludwig boundary condition.
We derive the spectrum with ML-ML and ML-free boundary conditions and show that the spectrum agrees with the continuum counterpart.
Even at finite lattice spacing, the charge lattice part completely agrees with those in the continuum counterpart, and only the deviation comes from the oscillator part modified by the cutoff.

In Section~\ref{sec:WavePacket}, we follow the real-time evolution of a fermion wavepacket from the Maldacena--Ludwig boundary condition. An incident left-moving wavepacket with charge $\bm Q_L=(1,0,0,0)$ produces an outgoing right-moving wavepacket with charge $\bm Q_R=(\frac12,\frac12,\frac12,\frac12)$. We construct a gauge-invariant fermion operator attached to a $(-1)^{F_R}$ line extending to the boundary. The transition amplitudes show that the reflected wavepacket overlaps with the states created by this operator, and its overlap with the original left-moving fermion vanishes. We identify the reflected excitation as a spinor by the charge and operator overlaps, which gives a lattice description of fermion reflection at the Maldacena--Ludwig boundary.

One open problem is to construct the topological triality defect, the
timelike counterpart of the chiral triality operator $D_L$. A possible
approach is to gauge the chiral fermion parity on a half-line and then
fix the gauge. It would also be interesting to derive $D_L$ itself
directly from gauging and gauge fixing, following the construction for
the transverse-field Ising model in~\cite{Seiberg:2024gek}.

\section*{Acknowledgements}
The authors thank Yuji Tachikawa for valuable discussions. 
TN is supported by MEXT KAKENHI Grant No.~23K13094 and 24H00944 and by JST PRESTO Grant No.~JPMJPR2359.
KT is supported in part by the Forefront Physics and Mathematics Program to Drive Transformation (FoPM), a World-leading Innovative Graduate Study (WINGS) Program at the University of Tokyo, and in part by WPI Initiative, MEXT, Japan at Kavli IPMU, the University of Tokyo.
MW is supported by a Grant-in-Aid for JSPS Fellows No.~22KJ1777 and by a Grant-in-Aid for Early-Career Scientists No.~25K17387.

\appendix

\section{Fock basis of Majorana fermions}

\label{appendix:fock_basis}

Compared with the bosonic model, the unconstrained Hilbert space of the fermionic Villain model contains in addition the Fock space of the Majorana fermions $\psi^I_j$ and $\tilde\psi^I_j$. Here, we present a convenient Fock basis. Let $\ket0$ denote the state annihilated by the complex fermions $d^I_j=(\psi^I_j+i\tilde\psi^I_{j+1})/2,\ j=1,\dots,N$ with $\tilde\psi^I_{N+1}=\tilde\psi^I_1$, and define the Fock basis with the phase convention:
\begin{align}
    \ket{n}&=D^1D^2D^3D^4\ket0,\\
    D^I&=(-1)^{\sum_{j=1}^N(j-1)s^I_j}(d_1^{I\dag})^{(n^I_{\frac32}+1)/2}\cdots(d_N^{I\dag})^{(n^I_{N+\frac12}+1)/2},\quad n^I_{j+\frac12}=\pm 1,
\end{align}
where $s^I_j=(n^I_{j+\frac12}+1)/2$. The Majorana bilinears and quartic products act on this basis as follows:
\begin{align}
    i\psi^I_j\tilde\psi^I_{j+1}\ket{n}&=n^I_{j+\frac12}\ket{n},\quad 1\le j\le N,\\
    i\tilde\psi^I_j\psi^I_j\ket{n}&=\ket{n\ \text{with}\ n^I_{j\pm\frac12}\ \text{flipped}},\quad 2\le j\le N,\\
    i\tilde\psi^I_1\psi^I_1\ket{n}&=-\left(\prod_{k=1}^Nn^I_{k+\frac12}\right)\ket{n\ \text{with}\ n^I_{N+\frac12},n^I_{\frac32}\ \text{flipped}},\label{eq:flip-j=1}\\
    \tilde\psi^1_1\tilde\psi^2_1\tilde\psi^3_1\tilde\psi^4_1\ket{n}&=\left(\prod_{k=1}^Nn^2_{k+\frac12}n^4_{k+\frac12}\right)\ket{n\ \text{with}\ \bm n_{N+\frac12}\ \text{flipped}},\\
    \psi^1_N\psi^2_N\psi^3_N\psi^4_N\ket{n}&=\left(\prod_{k=1}^Nn^2_{k+\frac12}n^4_{k+\frac12}\right)n^1_{N+\frac12}n^2_{N+\frac12}n^3_{N+\frac12}n^4_{N+\frac12}\ket{n\ \text{with}\ \bm n_{N+\frac12}\ \text{flipped}}.
\end{align}
The phase factor in \eqref{eq:flip-j=1} is fixed by the identity
\begin{equation}
    \prod_{j=1}^Ni\tilde\psi^I_j\psi^I_j=-\prod_{j=1}^Ni\psi^I_j\tilde\psi^I_{j+1}.
\end{equation}

\section{Spectra of the Villain Hamiltonian}
In this section, we study the spectra of periodic chains and open chains with Neumann, Dirichlet, or mixed Dirichlet-Neumann boundary conditions.

\subsection{Periodic chain}
\label{appendix:p-bc}
The Hamiltonian of a periodic chain of $N$ sites is
\begin{equation}
    H=\sum_{j=1}^N\left(m_j^2+\frac14w_{j+\frac12}^2\right),
\end{equation}
and the commutation relations are
\begin{equation}
    \label{eq:mw-commutation-relation}
    [m_j,m_l]=[w_{j+\frac12},w_{l+\frac12}]=0,\quad
    [m_j,w_{l+\frac12}]=\frac{i}{2\pi}(\delta_{j,l+1}-\delta_{j,l}). 
\end{equation}
As in the bosonic model\cite{Seifnashri:2026ema,Lu:2026itw}, we define the Fourier-transformed operators as
\begin{equation}
    M_k=\frac{1}{\sqrt N}\sum_{j=1}^N\exp\left(-\frac{2\pi ikj}{N}\right)m_j,\quad
    W_k=\frac{1}{\sqrt N}\sum_{j=1}^N\exp\left(-\frac{2\pi ikj}{N}\right)w_{j+\frac12}.
\end{equation}
In terms of these variables, the Hamiltonian is written as
\begin{equation}
    H=\sum_{k=0}^{N-1}\left(M_k^\dagger M_k+\frac{1}{4}W_k^\dagger W_k\right).
\end{equation}
The $k=0$ modes are the charges $Q_m=M_0\sqrt{N},Q_w=W_0\sqrt{N}$. For the $k\ge1$ modes, we define the annihilation operators as
\begin{equation}
    a_k=\sqrt\frac{\pi}{\sin\frac{\pi k}{N}}\left(M_k+\frac{1}{2}e^{-i\pi k/N}W_k\right),\quad k=1,2,\dots,N-1,
\end{equation}
and then the Hamiltonian takes the following form:
\begin{equation}
    H=\frac{Q_L^2+Q_R^2}{2N}+\sum_{k=1}^{N-1}\omega_k\left(a_k^\dagger a_k+\frac{1}{2}\right),
\end{equation}
where the frequency is
\begin{equation}
    \omega_k=\frac{1}{\pi}\sin\frac{\pi k}{N}.
\end{equation}

\subsection{Neumann boundary condition}
\label{appendix:nn-bc}
The Hamiltonian of an open chain of $N$ sites with Neumann boundary conditions is
\begin{equation}
    H=\sum_{j=1}^Nm_j^2+\frac{1}{4}\sum_{j=1}^{N-1}w_{j+\frac12}^2.
\end{equation}
We define
\begin{equation}
    M_k=\sqrt\frac{2}{N}\sum_{j=1}^N\cos\left[\frac{\pi k}{N}\left(j-\frac{1}{2}\right)\right]m_j,\quad W_k=\sqrt\frac{2}{N}\sum_{j=1}^{N-1}\sin\left(\frac{\pi kj}{N}\right)w_{j+\frac12}.
\end{equation}
The annihilation operators are
\begin{equation}
    a_k=\frac{1}{\sqrt{\omega^N_k}}\left(M_k-\frac{i}{2}W_k\right),\quad k=1,2,\dots,N-1,
\end{equation}
where the frequency is
\begin{equation}
    \omega^N_k=\frac{1}{\pi}\sin\frac{\pi k}{2N},\quad k=1,2,\dots,N-1.
\end{equation}
The zero mode is
\begin{equation}
    Q_N=\sqrt{2N}M_0.
\end{equation}
The Hamiltonian becomes
\begin{equation}
    H=\frac{Q_N^2}{4N}+\sum_{k=1}^{N-1}\omega^N_k\left(a^\dagger_ka_k+\frac{1}{2}\right).
\end{equation}

\subsection{Dirichlet boundary condition}
\label{appendix:dd-bc}
The Hamiltonian of an open chain of $N$ sites with Dirichlet boundary conditions is
\begin{equation}
    H=\sum_{j=1}^Nm_j^2+\frac{1}{4}\sum_{j=0}^Nw_{j+\frac12}^2.
\end{equation}
We define
\begin{equation}
    M_k=\sqrt\frac{2}{N+1}\sum_{j=1}^N\sin\left(\frac{\pi kj}{N+1}\right)m_j,\quad W_k=\sqrt\frac{2}{N+1}\sum_{j=0}^{N}\cos\left[\frac{\pi k}{N+1}\left(j+\frac{1}{2}\right)\right]w_{j+\frac12}.
\end{equation}
The annihilation operators are
\begin{equation}
    a_k=\frac{1}{\sqrt{\omega^D_k}}\left(M_k+\frac{i}{2}W_k\right),\quad k=1,2,\dots,N,
\end{equation}
where
\begin{equation}
    \omega^D_k=\frac{1}{\pi}\sin\frac{\pi k}{2(N+1)},\quad k=1,2,\dots,N
\end{equation}
is the frequency of the mode $k$ for the Dirichlet boundary condition. The zero mode is
\begin{equation}
    Q_D=\sum_{j=0}^Nw_{j+\frac12}=\sqrt\frac{N+1}{2}W_0.
\end{equation}
The Hamiltonian becomes
\begin{equation}
    H=\frac{Q_D^2}{4(N+1)}+\sum_{k=1}^N\omega^D_k\left(a^\dagger_ka_k+\frac{1}{2}\right).
\end{equation}

\subsection{Dirichlet-Neumann boundary condition}
\label{appendix:dn-bc}
The Hamiltonian with the Dirichlet-Neumann boundary condition is
\begin{equation}
    H=\sum_{j=1}^Nm_j^2+\frac{1}{4}\sum_{j=0}^{N-1}w_{j+\frac12}^2.
\end{equation}
We define
\begin{align}
    M_k&=\sqrt\frac{2}{N+\frac12}\sum_{j=1}^N\sin\left(\frac{(2k-1)\pi}{2N+1}j\right)m_j,\\
    W_k&=\sqrt\frac{2}{N+\frac12}\sum_{j=0}^{N-1}\cos\left[\frac{(2k-1)\pi}{2N+1}\left(j+\frac12\right)\right]w_{j+\frac12}.
\end{align}
The annihilation operators are
\begin{equation}
    a_k=\frac{1}{\sqrt{\omega_k^{DN}}}\left(M_k+\frac{i}{2}W_k\right),\quad k=1,2,\dots,N,
\end{equation}
where the frequency is
\begin{equation}
    \omega_k^{DN}=\frac{1}{\pi}\sin\left(\frac{(2k-1)\pi}{4N+2}\right),\quad k=1,2,\dots,N.
\end{equation}
There is no zero mode in this boundary condition. The Hamiltonian becomes
\begin{equation}
    H=\sum_{k=1}^N\omega_k^{DN}\left(a_k^\dagger a_k+\frac{1}{2}\right).
\end{equation}

\section{Details of the symmetric mass generation}
\label{sec:FKdetail}
In this section, we study the ground state of the Gross--Neveu and  Fidkowski--Kitaev interactions. 
\subsection{Gross--Neveu interactions and the $\mathbb{Z}_2$ symmetry breaking}

 The Gross--Neveu interaction is
\begin{align}
H_{\text{GN}} = -g \sum_{i = 1}^{N} \sum_{I<J}^4 \cos (2\tilde{\phi}_{i+\frac12}^I) \cos (2\tilde{\phi}_{i+\frac12}^J).
\end{align}
In the limit $g\to \infty$, the minima of the potential is achieved at 
\begin{align}
&\cos (2\tilde{\phi}_{i+\frac12}^1) = \cos (2\tilde{\phi}_{i+\frac12}^2) = \cos (2\tilde{\phi}_{i+\frac12}^3) = \cos (2\tilde{\phi}_{i+\frac12}^4) = 1 \notag \\
\text{or} \quad & \cos (2\tilde{\phi}_{i+\frac12}^1) = \cos (2\tilde{\phi}_{i+\frac12}^2) = \cos (2\tilde{\phi}_{i+\frac12}^3) = \cos (2\tilde{\phi}_{i+\frac12}^4) = -1
\end{align}
for each $i$.
At first sight, there is a huge degeneracy of $2^N$; once we consider the kinetic term, the degeneracy is lifted, and we find the ordinary $\mathbb{Z}_2$ symmetry breaking.

The motion of $(\tilde{\phi}_{i+\frac12}^I,\tilde{p}_{i+\frac12}^I)$ is determined by the Gross--Neveu term.
Using the gauge transformation by $G_{i+\frac12}^I$, we can choose $\tilde{\phi}_{i+\frac12}^I$ to be 
\begin{align}
\tilde{\phi}_{i+\frac12}^I  = \frac{\pi}{2} \epsilon_{i+\frac12}, \qquad \epsilon_{i+\frac12} = 0\  \text{or}\ 1.
\end{align}

The remaining term is 
\begin{align}
H  = \sum_{i=1}^N \sum_{I=1}^4 (p_i^I)^2 + E_0 ^{\text{fixed}},
\end{align}
with the constraint 
\begin{align}
G_i^I = e^{i(2\pi p_i^I+\tilde\phi_{i+\frac12}^I-\tilde\phi_{i-\frac12}^I)} i\tilde{\psi}_i^I\psi_i^I = e^{2\pi i p_i^I} e^{i\frac{\pi}{2}(\epsilon_{i+\frac12}-\epsilon_{i-\frac12})} i\tilde{\psi}_i^I\psi_i^I = 1.
\end{align}
Through the dependence on $\epsilon_{i+\frac12}$, the  quantization of $p_i^I$ also depends on $\epsilon_{i+\frac12}$ as 
\begin{align}
p_i ^I \in  \frac{1}{2}\mathbb{Z} - \frac{1}{4} (\epsilon_{i+\frac12}- \epsilon_{i-\frac12}).
\end{align}
Therefore, if $\epsilon_{i-\frac12} \neq \epsilon_{i+\frac12}$ the remaining rotors acquire a larger energy through the twisted boundary condition by $\epsilon_{i+\frac12}- \epsilon_{i-\frac12}$.
In this way, in the ground state we have $\epsilon_{i+\frac12} = \epsilon_{i-\frac12}$ and  have two degenerate vacua with 
\begin{align}
&\cos (2\tilde{\phi}_{i+\frac12}^1) = \cos (2\tilde{\phi}_{i+\frac12}^2) = \cos (2\tilde{\phi}_{i+\frac12}^3) = \cos (2\tilde{\phi}_{i+\frac12}^4) = 1 \quad \text{for all } i \notag \\
\text{or} \quad & \cos (2\tilde{\phi}_{i+\frac12}^1) = \cos (2\tilde{\phi}_{i+\frac12}^2) = \cos (2\tilde{\phi}_{i+\frac12}^3) = \cos (2\tilde{\phi}_{i+\frac12}^4) = -1 \quad  \text{for all } i.
\end{align}
Introducing the variable $\sigma_{i+\frac12} = (-1)^{\epsilon_{i+\frac12}} \in \{ \pm 1 \}$, the lowest energy in each configuration of $\epsilon_{i+\frac12}$ is also written as 
\begin{align}
H \approx \frac{1}{8} \sum_{i=1}^N ( 1 -\sigma_{i+\frac12}\sigma_{i+\frac32}) + E_0 ^{\text{fixed}},
\end{align}
which takes the Ising-like form.

\subsection{Symmetric mass generation by the Fidkowski--Kitaev interactions}
We use the interaction $H_{FK}^{<}$ in \eqref{eq:FK-left} to study the bulk of the interacting region $j\leq 0$ in \eqref{eq:fk-wall-potential}.

The total Hamiltonian is
\begin{align}
H &= H_{0} + H_{FK}^{<} \notag \\
&= \frac12\sum_{\ell = 1}^{2N} \sum_{I=1}^4 (\bm{e}_I\cdot \bm{\Phi}_{\ell})^2  + H_{FK}^{<}.
\end{align}
In the strong-coupling limit $g\to\infty$, the potential is minimized when
\begin{align}
\cos (\Theta_{j+\frac12}^2)  = \cos (\Theta_{j+\frac12}^3)  = \cos (\Theta_{j+\frac12}^4)  = \Gamma_{j} \cos A_{j} = \pm 1, 
\end{align}
We can choose the gauge 
\begin{align}
\Theta_{j+\frac12}^2 =\Theta_{j+\frac12}^3  =\Theta_{j+\frac12}^4 =0, \quad A_j = 0 \quad \text{and}\quad   \Gamma_j = 1, \qquad j\leq 0. 
\end{align}
In this gauge, the remaining rotor Hamiltonians are 
\begin{align}
H \approx  \sum_{i = 1}^N \Big( \frac{1}{4}(\bm{e}_1\cdot \tilde{\bm{p}}_{i+\frac12})^2 +  \sum_{I=2}^4 (\bm{e}_I\cdot \bm{p}_i)^2   \Big)  + E_0 ^{fixed},
\end{align}
subject to the remaining constraints
\begin{align}
G _i^1 G_i^2 & = e^{2\pi i (p^1_i + p^2_i )} (i \tilde{\psi}_i^1\psi_i^1)(i \tilde{\psi}_i^2 \psi_i^2) = e^{2\pi i (\bm{e}_3+\bm{e}_4)\cdot\bm{p}_i}(i \tilde{\psi}_i^1\psi_i^1)(i \tilde{\psi}_i^2 \psi_i^2) = 1  \notag \\
G _i^1 G_i^3& = e^{2\pi i (p^1_i + p^3_i )} (i \tilde{\psi}_i^1\psi_i^1)(i \tilde{\psi}_i^3 \psi_i^3)= e^{2\pi i (\bm{e}_2+\bm{e}_4)\cdot\bm{p}_i}(i \tilde{\psi}_i^1\psi_i^1)(i \tilde{\psi}_i^3 \psi_i^3) = 1 \notag \\
G _i^1 G_i^4& = e^{2\pi i (p^1_i + p^4_i )} (i \tilde{\psi}_i^1\psi_i^1)(i \tilde{\psi}_i^4 \psi_i^4) = e^{2\pi i (\bm{e}_2+\bm{e}_3)\cdot\bm{p}_i}(i \tilde{\psi}_i^1\psi_i^1)(i \tilde{\psi}_i^4 \psi_i^4) = 1 \notag \\
(G_{i+\frac12}^1)^{-1}\prod_{I=2}^4 G_{i+\frac12}^I &=e^{i\pi(-\tilde p_{i+\frac12}^1+\tilde p_{i+\frac12}^2+\tilde p_{i+\frac12}^3+\tilde p_{i+\frac12}^4)}\Gamma_i\tilde{\Gamma}_{i+1} = e^{2\pi i\bm e_1\cdot\tilde{\bm p}_{i+\frac12}}\Gamma_i\tilde{\Gamma}_{i+1} = 1.
\end{align}
In the ground state, $\bm{e}_I\cdot\bm{p}_i=0$ for $I=2,3,4$ and $\bm{e}_1\cdot\tilde{\bm{p}}_{i+\frac12}=0$. The compactness of each rotor gives a gap.
Together with the condition $\Gamma_i = 1$, the fermion part is also completely fixed.

\section{Calculation of wavepackets}

\subsection{Expectation values in single-fermion states}
\label{appendix:one-fermion}

In this section, we derive the matrix elements needed to compute expectation values in the state \eqref{eq:initial-state}. It suffices to calculate the matrix elements
\begin{align}
    O_{jk}&=\bra0\Psi_{L,j}^\dagger O\Psi_{L,k}\ket0\\
    &=\bra0\exp\left[-i\left(\frac{\phi_j}{2}-\tilde\phi_{j+\frac{1}{2}}\right)\right]O\exp\left[i\left(\frac{\phi_k}{2}-\tilde\phi_{k+\frac{1}{2}}\right)\right]\psi_j\psi_k\ket0,
\end{align}
where we assume that the operator $O$ contains no Majorana fermions. For $j<k$, we can eliminate the auxiliary Majorana operators by inserting a suitable product of the Gauss law operators
\begin{equation}
    G_{l+\frac12}=i\psi_l\tilde\psi_{l+1}\exp\left[i\pi\tilde{p}_{l+\frac12}\right],\quad
    G_l=i\tilde\psi_l\psi_l\exp\left[i\left(2\pi p_l+\tilde\phi_{l+\frac12}-\tilde\phi_{l-\frac12}\right)\right],
\end{equation}
which act trivially on physical states. We can insert the product
\begin{equation}
    \label{eq:gauss-law-product}
    \begin{aligned}
    &G_{j+\frac12}^{-1}G_{j+1}G_{j+\frac32}^{-1}\cdots G_{k-1}G_{k-\frac12}^{-1}G_k\\
    &=-i\exp\left[i\left(-\pi\sum_{l=j}^{k-1}\tilde{p}_{l+\frac12}
    +2\pi\sum_{l=j+1}^kp_l
    +\tilde\phi_{k+\frac12}-\tilde\phi_{j+\frac12}\right)\right]\psi_j\psi_k\\
    &=\exp\left[i\left(\tilde\phi_{k+\frac12}-\tilde\phi_{j+\frac12}\right)\right]
    \exp\left[-i\pi\sum_{l=j}^{k-1}\tilde{p}_{l+\frac12}+2\pi i\sum_{l=j+1}^kp_l\right]
    \psi_j\psi_k,
    \end{aligned}
\end{equation}
where we used the Baker--Campbell--Hausdorff (BCH) formula. Then, we get
\begin{equation}
    O_{jk}=i\bra0O^{(j)}\exp\left[2\pi i\sum_{l=j+1}^kp_l-i\pi\sum_{l=j}^{k-1}w_{l+\frac12}\right]\ket0,
\end{equation}
where we again used the BCH formula and
\begin{equation}
    \label{eq:o-j}
    O^{(j)}=\exp\left[-i\left(\frac{\phi_j}{2}-\tilde\phi_{j+\frac{1}{2}}\right)\right]O\exp\left[i\left(\frac{\phi_j}{2}-\tilde\phi_{j+\frac{1}{2}}\right)\right].
\end{equation}
Since the operator $O$ is one of the densities \eqref{eq:densities}, $O^{(j)}$ is at most quadratic in $p$ and $w$.

We collect the gauge-invariant variables into the vector
\begin{equation}
    \bm X=(p_1,\dots,p_N,w_{\frac32},\dots,w_{N-\frac12})^T
\end{equation}
and define the antisymmetric commutator matrix $J$ by
\begin{equation}
    [X_a,X_b]=iJ_{ab}.
\end{equation}
We write $H=\frac{1}{2}\bm X^Th\bm X$. Since $O^{(j)}$ is at most quadratic in $\bm X$, every matrix element above reduces to vacuum expectation values of the form
\begin{equation}
  \bra0e^{i\bm\beta\cdot \bm X}\ket0,\quad\bra0X_a e^{i\bm\beta\cdot \bm X}\ket0,\quad\bra0X_aX_b e^{i\bm\beta\cdot\bm X}\ket0,
\end{equation}
where we define the vector $\bm\beta$ by
\begin{equation}
    \bm\beta\cdot\bm X=2\pi\sum_{l=j+1}^kp_l-\pi\sum_{l=j}^{k-1}w_{l+\frac{1}{2}}.
\end{equation}
The vacuum is the ground state of a quadratic Hamiltonian in the sector where the zero mode $Q_m$ vanishes, and is therefore a Gaussian state with zero mean. Its covariance
$\Sigma_{ab}=\frac{1}{2}\bra0\{X_a,X_b\}\ket0$ follows from the standard normal-mode (Williamson) decomposition~\cite{Williamson_1936,Serafini:2017rrn}:
\begin{align}
  \Sigma=\frac{1}{2}h^{-1/2}\,|K|\,h^{-1/2},
\end{align}
where
\begin{equation}
    K=h^{1/2}Jh^{1/2},\quad |K|=\sqrt{K^TK}.
\end{equation}
Then, its characteristic function is~\cite{Serafini:2017rrn}
\begin{equation}
    \label{eq:characteristic-function}
    \bra0e^{i\bm\gamma\cdot\bm X}\ket0=\exp\left(-\frac{1}{2}\bm\gamma^T\Sigma\bm\gamma\right).
\end{equation}
In particular, we get the two-point function
\begin{align}
  \bra0\Psi_{L,j}^\dagger\Psi_{L,k}\ket0=i\exp\left(-\frac{1}{2}\bm\beta^T\Sigma\bm\beta\right),\quad j<k.
\end{align}
Combining the characteristic function with $e^{i\bm\alpha\cdot\bm X}e^{i\bm\beta\cdot\bm X}=e^{i(\bm\alpha+\bm\beta)\cdot\bm X}\exp\left(-\frac{i}{2}\bm\alpha^TJ\bm\beta\right)$ and differentiating with respect to $\bm\alpha$ at $\bm\alpha=0$, we obtain
\begin{align}
  \bra0X_ae^{i\bm\beta\cdot\bm X}\ket0&=\mu_a\exp\left(-\frac{1}{2}\bm\beta^T\Sigma\bm\beta\right),\\
  \bra0X_aX_be^{i\bm\beta\cdot\bm X}\ket0&=\left(\Sigma_{ab}+\frac{i}{2}J_{ab}+\mu_a\mu_b\right)\exp\left(-\frac{1}{2}\bm\beta^T\Sigma\bm\beta\right),
\end{align}
where $\bm\mu=-\frac{1}{2}J\bm\beta+i\Sigma\bm\beta$. These expressions determine the matrix elements required to evaluate the expectation values in the state \eqref{eq:initial-state} for $j<k$. The matrix elements for $j=k$ follow directly from \eqref{eq:o-j}, while those for \(j>k\) are obtained by Hermitian conjugation:
\begin{equation}
    O_{jj}=\bra0O^{(j)}\ket0,\quad O_{kj}=O_{jk}^*.
\end{equation}

For the Maldacena--Ludwig boundary condition, the only changes required are to take four copies of the fermionic Villain model and to add two boundary variables
\begin{equation}
    \phi_{1,b}=\phi_1^1-\phi_1^2-\phi_1^3-\phi_1^4,\quad\phi_{N,b}=\phi_N^1-\phi_N^2-\phi_N^3-\phi_N^4.
\end{equation}
With these modifications, the calculation above remains essentially unchanged.

\subsection{Amplitudes}
\label{appendix:amplitudes}
We can also calculate the transition amplitude between two left-moving fermions:
\begin{equation}
    \bra{0}\Psi^\dagger_{L,j}e^{-i Ht}\Psi_{L,k}\ket0.
\end{equation}
The time evolution is given by
\begin{equation}
    e^{-i Ht}\Psi_{L,k}\ket0=\exp\left[i\left(\frac{\phi_k(-t)}{2}-\tilde\phi_{k+\frac12}(-t)\right)\right]\psi_ke^{-iE_0t}\ket0,
\end{equation}
where $\phi_k(-t)$ and $\tilde\phi_{k+\frac12}(-t)$ are linear combinations of $\phi,p,\tilde{p},\tilde\phi$ by linearity of the Heisenberg equations. The Majorana product $\psi_j\psi_k$ can be eliminated by inserting the product of the Gauss law operators as in~\eqref{eq:gauss-law-product}, which yields an exponential of a linear combination of $\phi,p,\tilde{p},\tilde\phi$. The product of such exponentials can be combined into a single exponential using the BCH formula. Since the amplitude is gauge invariant, we can rewrite the exponent as a linear combination of gauge-invariant quantities $p,w$. In the end, the amplitude reduces to the characteristic function~\eqref{eq:characteristic-function}.

For the Maldacena--Ludwig boundary condition, we can calculate the amplitude between a wavepacket and a spinor fermion state. The modifications required for the calculation are the same as in the calculation of expectation values.

\bibliographystyle{JHEP}
\bibliography{ref}

\end{document}